\documentclass[aps,pra,10pt,onecolumn,nofootinbib,superscriptaddress,longbibliography]{revtex4-2}
\usepackage{amsmath,amssymb,bm,amsthm}
\usepackage{physics}
\usepackage{array,booktabs,graphicx,xcolor}
\usepackage{tikz}
\usepackage{placeins}
\usepackage[colorlinks=true,linkcolor=blue,citecolor=blue,urlcolor=blue]{hyperref}

\usepackage{cleveref}

\providecommand{\proj}[1]{\ket{#1}\bra{#1}}
\newcommand{\id}{\mathbb I}
\newcommand{\Li}{\mathcal L}
\newcommand{\D}{\mathcal D}

\begin{document}

\title{Benchmarking Boundary-Driven Open-System Simulation with Optimized Circuits and Time Steps}
\author{Abhishek Shringi}
\affiliation{Department of Computer Science and Engineering, Pennsylvania State University, University Park, PA 16802, USA}
\author{Xiantao Li}
\affiliation{Department of Mathematics, Pennsylvania State University, University Park, PA 16802, USA}
\author{Mahmut Taylan Kandemir}
\affiliation{Department of Computer Science and Engineering, Pennsylvania State University, University Park, PA 16802, USA}

\begin{abstract}
 Open quantum systems govern dissipation, relaxation, and nonequilibrium transport, making their simulations a key computational primitive in quantum computing. Although quantum processors avoid exponential classical density-matrix scaling by realizing dissipation via ancilla coupling and reset, practical steady-state preparation is limited by entangling-gate overhead, circuit depth, ancilla control routing, and statistical sampling costs. Here, we benchmark and optimize digital quantum circuits for preparing stationary populations and transport currents in boundary-driven open spin chains. 
 Comparing coherent shared-label dilations, dynamic feed-forward circuits, and rate-weighted randomized dissipation, we show that sampling one compensated boundary jump per step yields an endpoint-local, $N+2$-qubit Lie-Trotter circuit with markedly lower two-qubit gate and reset overhead. 
 To further compress circuit depth, we introduce an offline warped-cosine time-step schedule validated by exact covariance propagation, which pairs coarse initial steps for fast relaxation with fine final steps to suppress stationary bias—cutting step counts by over $80\%$ (up to $85.6\%$ at $N=100$) 
 for nonequilibrium steady states and transferring effectively to interacting XXZ chains. Combining resource scaling through $N=100$ with ten-site IBM-Phoenix experiments, we demonstrate the trade-offs between per circuit compression, sampling overhead, and observable-dependent error mitigation.
\end{abstract}

\maketitle

\section{Introduction}
Simulating a general open quantum system usually involves following coherent dynamics alongside irreversible exchange with an environment, and it is a key computational task for a quantum computer. The applications are natural: Dissipation governs relaxation and transport in many physical systems, including the qubits of the processor itself. A classical calculation must, in general, store a density matrix with exponentially many entries, whereas a quantum processor holds the system state directly and can realize dissipation by coupling the system to ancilla qubits that are reset. For Lindblad dynamics, fault-tolerant algorithms with favorable scaling in evolution time, precision, and system size are available, see \cite{CleveWang2017,ChildsLi2017,LiWang2023,DingLiLin2024, WangYe2026,Chen2026QueryOptimal,Yu2025TwoAncillas} and for suitably encoded input models, they promise exponential savings over propagating the full density matrix. In the analog setting, Kashyap \emph{et al.} showed that local observables of the dynamics and the fixed-point values of rapidly mixing local observables carry a superpolynomial quantum advantage if $\mathrm{BQP}\ne\mathrm{BPP}$~\cite{Kashyap2025Accuracy}. Whether an advantage appears depends on the problem, and some structured open systems remain classically tractable. 

On the other hand, preparing a steady state is a different task from simulating a transient, and the difference matters for circuit design. A transient simulation must reproduce the state at prescribed physical times. If only stationary observables are wanted, the intermediate dynamics merely carry the system to the target, and the time steps need not resolve the physical trajectory. It is also important to point out that driving the system to a steady state is also different from thermal state preparation. The latter target is often the easier case, because their form is known and detailed balance guides the choice of a dissipative generator~\cite{Chen2025Thermal}. A steady state driven by two unequal reservoirs is not a Gibbs state of the system Hamiltonian, and it carries transport coherences. In general, steady states do not admit an explicit function form. The benchmarks in this paper will show this distrinction. The product equilibrium of two equal reservoirs is left exactly invariant by our discrete channels at any step size, whereas every finite step shifts the current-carrying state, and that shift sets the accuracy required of the final steps.

Our main contributions concern the implementation and practical cost of
first-order circuits for preparing stationary populations
and currents in boundary-dissipative XX chains.
(i) We compare coherent shared-label circuits, dynamic circuits using
measurement and feed-forward, and a randomized single-jump construction,
and adopt the randomized approach for our steady-state preparation
studies. Sampling one rate-compensated boundary jump at each Lie-Trotter
step gives endpoint-local system-ancilla interactions with one bath
interaction and reset per step. We assess the resulting reduction in
circuit overhead together with the finite-step error and
trajectory-sampling cost of this choice.
(ii) We develop an offline time-step selection procedure that reduces the
number of preparation steps under a prescribed population-and-current
error tolerance. Comparisons across loss-only, equal-reservoir, and
unequal-reservoir models reveal how target preservation and finite-step
stationary bias determine the benefit of nonuniform schedules.
(iii) We assess resource scaling through 100 system qubits, including
native gate counts, circuit depth, and logical T synthesis costs.
We evaluate trajectory-sampling requirements separately and estimate the
additional measurement workload, distinguishing per-circuit savings from
the total cost of estimating observables.
(iv) We evaluate the circuit implementations on superconducting hardware(IBM Phoenix)
using matched comparisons, preparation controls, and error-mitigation
experiments. These measurements distinguish agreement with the ideal
executed circuits from accuracy relative to the physical stationary
target.

The XX chains in this work serve as test beds. We work with such a tractable family on purpose: its exact solutions let us measure circuit and observable errors directly.
 In particular, their equilibrium states are product states, and their driven steady state is a Gaussian state that can be prepared directly with fewer gates than any dissipative circuit considered here. We do not propose a better way to prepare these particular states. We use them to measure exactly how much the compilation of a step and the choice of step sizes change the cost of reaching stationary observables with a dissipative circuit. The schedules are optimized offline and executed as fixed circuits. Our experiments suggest that they reduce the number of gates and leave the relaxation rate of the continuous generator unchanged. On the other hand, the control-removal and randomized-dissipation constructions do not
require an analytical steady state or covariance closure, and extend
directly to interacting chains with integrability-breaking fields,
as illustrated in Sec.~\ref{sec:xxz_extension}. 
\subsection{Related works}
Open-system dynamics has been simulated on superconducting hardware in several ways. Han \emph{et al.} implemented Trotterized Markovian dynamics in a cavity experiment, including higher-order decompositions and noise extrapolation, using a resettable transmon ancilla~\cite{Han2021Trotter}, and Cai \emph{et al.} realized arbitrary channels on a four-dimensional cavity system through measurement and feedback~\cite{Cai2021ArbitraryChannels}. Collision-model circuits on IBM devices have resolved Markovian, non-Markovian, and collective dissipation~\cite{GarciaPerez2020,Cattaneo2023Collective}, and quantum imaginary-time evolution and adaptive variational circuits offer other digital routes~\cite{Kamakari2022,Chen2024AdaptiveOpen}. With engineered dissipation, Mi \emph{et al.} prepared quantum-correlated states on up to 49 superconducting qubits and drove transport between reservoirs at different chemical potentials~\cite{Mi2024EngineeredDissipation}. Other experiments have studied the dissipative dynamics of graph-state stabilizers and multiple steady states~\cite{Shirizly2024Graph,Li2025MultipleSteady}. The circuits involved are relatively large. Driven-dissipative simulations have used up to 2000 entangling gates~\cite{Rost2025}, and dynamic-circuit simulations of collective dissipation have reached 86 emitters on 129 qubits, with about 8000 two-qubit gates in the largest circuits~\cite{Tirado2026}. At this scale, the number of entangling gates needed to reach a given stationary observable is a main limitation on accuracy, and it is the overhead that we aim to reduce in this work.

On the algorithmic side, Hamiltonian dilation~\cite{DingLiLin2024} provides a systematic way to turn a Lindblad generator into circuits, and randomized constructions reduce the ancilla and gate overhead~\cite{DiBartolomeo2024,chen2025,Kato2026}. Closest to our setting, Garg \emph{et al.} study collision-model algorithms that use at most $n+2$ qubits and estimate resources for a ten-qubit XX chain with amplitude damping~\cite{Garg2025CollisionModels}. Borras and Marvian show that probabilistic dissipative operations admit second-order splittings for a class of Lindblad generators~\cite{BorrasMarvian2025}. Circuit depth can also be reduced by combining several discretizations through step-size extrapolation~\cite{MohammadipourLi2025}, or by adapting the circuit ansatz variationally~\cite{Chen2024AdaptiveOpen}. We use a first-order Lie--Trotter construction and optimize a nonuniform
time-step sequence offline while keeping the circuit structure fixed.
Dissipative state preparation beyond the small-step Lindblad regime has
been demonstrated previously: Seki \emph{et al.} implemented a ground-state
preparation protocol for transverse-field Ising chains with up to 19 spins
on a trapped-ion processor, using dissipative channels defined for
arbitrary time steps and circuits containing up to 4110 entangling
$R_{ZZ}$ gates before noise amplification~\cite{Seki2026DissipativeGround}.
Here, we target stationary populations and currents in boundary-driven
chains and quantify the gate savings obtained by replacing constant time
steps with a nonuniform schedule within the same first-order construction.

The effect of repeated circuit errors on steady states has also been recently reported. Wang \emph{et al.} analyzed perturbations of the effective generator and showed numerically that error mitigation recovers steady observables and relaxation rates of the dissipative XYZ model~\cite{WangZhangLi2022}. Their analysis relates the stationary bias to single-step errors in the perturbative regime. We instead propagate covariances exactly through a nonuniform sequence of steps, which lets us minimize the cost of a finite preparation under a fixed tolerance on the observables. Table~\ref{tab:positioning} summarizes how the present
approach compares with representative related work.

\begin{table}[t]
\centering
\caption{Representative related work and scope of the present study.}
\label{tab:positioning}

\small
\setlength{\tabcolsep}{3pt}

\newcommand{\poscell}[2]{%
  \parbox[t]{#1}{\raggedright\strut #2\strut}%
}

\begin{tabular}{lll}
\toprule

\poscell{0.25\linewidth}{\textbf{Work}}
&
\poscell{0.43\linewidth}{\textbf{Main focus}}
&
\poscell{0.26\linewidth}{\textbf{Validation and scope}}
\\
\midrule

\poscell{0.25\linewidth}{
  Ding et al.~\cite{DingLiLin2024}
}
&
\poscell{0.43\linewidth}{
  Systematic higher-order Hamiltonian dilations
}
&
\poscell{0.26\linewidth}{
  Theory and numerics
}
\\
\addlinespace[4pt]

\poscell{0.25\linewidth}{
  Chen et al.; Kato et al.~\cite{chen2025,Kato2026}
}
&
\poscell{0.43\linewidth}{
  Randomized Lindblad simulation with reduced ancilla
  and gate overhead
}
&
\poscell{0.26\linewidth}{
  Convergence analysis and resource estimates
}
\\
\addlinespace[4pt]

\poscell{0.25\linewidth}{
  Garg et al.~\cite{Garg2025CollisionModels}
}
&
\poscell{0.43\linewidth}{
  Collision-model simulation using at most $N+2$ qubits
}
&
\poscell{0.26\linewidth}{
  Resource estimates, including a ten-qubit XX chain
}
\\
\addlinespace[4pt]

\poscell{0.25\linewidth}{
  Peetz et al.~\cite{Peetz2024,Peetz2026}
}
&
\poscell{0.43\linewidth}{
  Sampled circuit ensembles for quantum-channel estimation
}
&
\poscell{0.26\linewidth}{
  IBM hardware: random-unitary channels and damped GHZ states
}
\\
\addlinespace[4pt]

\poscell{0.25\linewidth}{
  Mohammadipour and Li; Pillay et al.~
  \cite{MohammadipourLi2025,Pillay2026}
}
&
\poscell{0.43\linewidth}{
  Step-size extrapolation and classical search for
  product-formula step counts
}
&
\poscell{0.26\linewidth}{
  Theory and numerics
}
\\
\addlinespace[4pt]

\poscell{0.25\linewidth}{
  Tirado et al.~\cite{Tirado2026}
}
&
\poscell{0.43\linewidth}{
  Dynamic circuits for local and collective dissipation
}
&
\poscell{0.26\linewidth}{
  IBM hardware: up to 86 system qubits
}
\\
\addlinespace[4pt]

\poscell{0.25\linewidth}{
  Seki et al.~\cite{Seki2026DissipativeGround}
}
&
\poscell{0.43\linewidth}{
  Dissipative ground-state preparation with
  arbitrary-step channels
}
&
\poscell{0.26\linewidth}{
  Trapped-ion hardware: up to 19 spins
}
\\
\midrule

\poscell{0.25\linewidth}{
  \textbf{This work}
}
&
\poscell{0.43\linewidth}{
  Coherent, dynamic, and randomized circuit comparisons;
  warped-cosine schedules; gate and sampling costs at
  fixed stationary-observable tolerance
}
&
\poscell{0.26\linewidth}{
  Exact covariance benchmarks through $N=100$ and
  ten-site \texttt{ibm\_phoenix} experiments
}
\\

\bottomrule
\end{tabular}
\end{table}
\section{Boundary-driven models and observables}
\label{sec:models}
We consider a Markovian open quantum system, where the density matrix obeys the Lindblad equation~\cite{Lindblad1976,GoriniKossakowskiSudarshan1976}
\begin{equation}
 \dot\rho=\Li(\rho)=-i[H,\rho]+\sum_\alpha\D[V_\alpha](\rho),\qquad
 \D[V](\rho)=V\rho V^\dagger-\tfrac12\{V^\dagger V,\rho\}.
 \label{eq:lindblad}
\end{equation}

As the benchmark, we use an open XX chain,
\begin{equation}
 H=\frac J2\sum_{j=1}^{N-1}(X_jX_{j+1}+Y_jY_{j+1}),
 \label{eq:H}
\end{equation}
with $\hbar=1$, zero field, and hopping amplitude $J>0$. The computational convention is $Z\ket0=\ket0$, $Z\ket1=-\ket1$, $\sigma^-=\ket0\bra1$, and $\sigma^+=\ket1\bra0$. Only the endpoints couple to reservoirs:
\begin{equation}
 V_{b,+}=\sqrt{\Gamma p_b}\,\sigma^+_{s_b},\qquad
 V_{b,-}=\sqrt{\Gamma(1-p_b)}\,\sigma^-_{s_b},\qquad s_L=1,\ s_R=N.
 \label{eq:jumps}
\end{equation}
Here, $\Gamma>0$ is the total relaxation rate at each endpoint, and $p_b$ is its isolated equilibrium excitation population. In particular, an isolated endpoint satisfies $d\langle n_{s_b}\rangle/dt=\Gamma(p_b-\langle n_{s_b}\rangle)$.

Table~\ref{tab:models} defines the three benchmarks. Unless stated otherwise, we use $N=10$, $J=\Gamma=1$, and the initial state $\rho_0=(\id/2)^{\otimes N}$. This half-filled product mixture carries no transport coherence. On hardware, it is prepared by sampling random computational-basis strings, and the covariance calculations average over the mixture analytically. The circuit construction for this initial state is given in \ref{app:initial-state}.
\begin{table}[hpb]
\centering
\caption{Matched benchmark models. The coherent Hamiltonian, total endpoint rate, and initial state are fixed.}\label{tab:models}
\begin{tabular}{clccc}
\toprule
Model & Boundary process$\quad$ & $p_L$ & $p_R$ & $\quad$ Stationary character $\quad$ \\\midrule
1 & Loss only & 0 & 0 & Vacuum\\
2 & Equal reservoirs & 0.25 & 0.25 & Uniform mixed equilibrium\\
3 & Unequal reservoirs & 0.9 & 0.1 & Current-carrying steady state\\\bottomrule
\end{tabular}
\end{table}

The observables are excitation populations and left-to-right excitation currents,
\begin{equation}
 n_j=\frac{\id-Z_j}{2},\qquad
 I_j=\frac J2(Y_jX_{j+1}-X_jY_{j+1}).
 \label{eq:obs}
\end{equation}
They satisfy $d\langle n_j\rangle/dt=\langle I_{j-1}\rangle-\langle I_j\rangle$ in the interior, with endpoint source terms $\Gamma(p_b-\langle n_{s_b}\rangle)$. At stationarity, all bond currents agree. All populations are measured in one $Z$ setting, i.e., alternating $XYXY\cdots$ and $YXYX\cdots$ settings provide the two correlators on every bond.

\subsection{Equilibrium and nonequilibrium targets}
For $p_L=p_R=p$, the exact stationary state is given by
\begin{equation}
 \rho_*=[(1-p)\proj0+p\proj1]^{\otimes N}.
 \label{eq:eqtarget}
\end{equation}
The combined pump-and-loss dissipator at each endpoint annihilates this state, and it commutes with $H$ because it is a function of the total excitation number. Model 2 from \cref{tab:models} therefore has $\langle n_j\rangle_*=0.25$ and $\langle Z_j\rangle_*=0.5$ at every site. The nonzero magnetization is essential to the benchmark: depolarization favors $\langle Z_j\rangle=0$, whereas uncontrolled loss favors $+1$. An optional reservoir reversal to $p_L=p_R=0.75$ changes the exact uniform target to $-0.5$. Writing $\mathcal N=\sum_j n_j$, its exact statistical form for $0<p<1$ is
\begin{equation}
 \rho_* = \frac{e^{-\alpha\mathcal N}}{\operatorname{Tr}(e^{-\alpha\mathcal N})},
 \qquad \alpha=\log\frac{1-p}{p}.
 \label{eq:numbergibbs}
\end{equation}
This state is selected by the reservoirs. It is a Gibbs state of the excitation number $\mathcal N$ and differs from the canonical state $e^{-\beta H}/Z$ of the hopping Hamiltonian. Barra identifies such a product state of the XX chain as a thermodynamic equilibrium when the boundary baths are realized by local collisions~\cite{Barra2015BoundaryThermodynamics}. A local master equation fixes only the excitation balance at the boundaries. But a thermodynamically consistent realization must also account for the bath energies and for the work needed to sustain the collisions~\cite{DeChiara2018LocalThermodynamics}. 

It is important to point out that both the vacuum and the product state~\eqref{eq:eqtarget} can be prepared without two-qubit gates, by single-qubit preparation and classical sampling. Nevertheless, we use Models 1 and 2 to test the dissipative implementation itself: whether the target is preserved, and how quickly the observables relax to it.

A steady state need not have a single temperature. The apparent temperature seen through a given coupling channel depends on coherences and correlations~\cite{Latune2019ApparentTemperature}. In the transition networks studied by Pawutinan \emph{et al.}, apparent temperatures equalize when every cycle has length at most two but can remain unequal for longer cycles~\cite{Pawutinan2025ApparentTemperature}. These cycles live in the network of transitions and rates, not in the lattice of the spin chain. We therefore benchmark Model 2 through its uniform populations and magnetization and do not assign it a temperature. In Model 3, the bulk populations are uniform as well, and the persistent current is what marks the state as out of equilibrium.

For unequal reservoirs and $N\ge3$, the exact stationary values are~\cite{yamanaka2023}
\begin{align}
 I_*&=\frac{2J^2\Gamma}{\Gamma^2+4J^2}(p_L-p_R),\label{eq:ness}\\
 n_{1,*}&=p_L-I_*/\Gamma,\quad n_{N,*}=p_R+I_*/\Gamma,\quad
 n_{j,*}=\tfrac12(p_L+p_R)\quad(2\le j\le N-1).
\end{align}
Model 3 thus has endpoint populations $0.58$ and $0.42$, interior populations $0.5$, and $I_*/J=0.32$. The interior profile is flat, as expected for this homogeneous XX chain. Appendix~\ref{app:target} derives these values directly from the Lyapunov equation.

Model 3 can also be prepared directly. Its stationary density operator is a number-conserving fermionic Gaussian state. Writing $C_*=U_{\mathrm G}\operatorname{diag}(\nu_1,\ldots,\nu_N)U_{\mathrm G}^\dagger$, one samples independent mode occupations with probabilities $\nu_a$ and applies the fermionic mode transformation associated with $U$, which adjacent Givens rotations implement efficiently~\cite{Kivlichan2018LinearDepth,Jiang2018GaussianCircuits}. For ten sites the occupations lie between $0.192$ and $0.808$, and at most 45 rotations, or 90 CZ gates with the two-CZ exchange synthesis, prepare the full stationary state without bath qubits. When the target is known, this direct construction is cheaper than every dissipative circuit benchmarked below.

\subsection{Exact covariance reference}
Define Jordan-Wigner operators and the covariance convention by
\begin{equation}
 f_j=\left(\prod_{\ell<j}Z_\ell\right)\sigma_j^-,\qquad
 C_{ij}=\tr(\rho f_j^\dagger f_i).
\end{equation}
The closed correlation description follows the quadratic-open-system framework~\cite{prosen2008} and the exact boundary-driven XX solution~\cite{yamanaka2023}. Let $H_{\rm sp}$ be the real tridiagonal matrix with off-diagonal entries $J$, and write $\Pi_j=\ket j\bra j$ in the single-particle space. Then we find the dynamic Lyapunov equation,
\begin{align}
 \dot C&=AC+CA^\dagger+P,\label{eq:cov}\\
 A&=-iH_{\rm sp}-\tfrac12G,\quad G=\Gamma(\Pi_1+\Pi_N),\quad
 P=\Gamma(p_L\Pi_1+p_R\Pi_N).
\end{align}
The endpoint action on even bilinears retains the Jordan--Wigner strings and closes without a moment-factorization assumption. For a connected chain with $J\ne0$ and $\Gamma>0$, $A$ is stable. The continuous Lyapunov equation and exact transient solution are
\begin{equation}
 AC_*+C_*A^\dagger+P=0,\qquad
 C(t)=C_*+e^{tA}[C(0)-C_*]e^{tA^\dagger}.
 \label{eq:exact}
\end{equation}
The observables follow as $\langle n_j\rangle=C_{jj}$ and $\langle I_j\rangle=2J\operatorname{Im}C_{j,j+1}$. Here $C(0)=\id_N/2$, $C_*=0$ in Model 1, and $C_*=0.25\id_N$ in Model 2.

All three models have the same relaxation matrix $A$ and therefore the same covariance decay spectrum. For equal reservoirs,
\begin{equation}
 C_p(t)-p\id_N=(\tfrac12-p)e^{tA}e^{tA^\dagger}.
 \label{eq:equalrelax}
\end{equation}
The covariance error of Model 2, and with it every local-observable error, is therefore exactly half that of Model 1 at all times. Model 2 reaches a given tolerance earlier only because it starts closer to its target.  The difference that matters for discretization lies elsewhere: finite steps preserve the vacuum and the equal-reservoir target exactly, but not the current-carrying target.

The covariance reference needs $O(N^2)$ memory and $O(N^3)$ dense linear algebra. At $N=10$ in complex128, the density matrix occupies 16~MiB, a dense Liouvillian 16~TiB, and $C$ only 1.56~KiB. Each sampled free-fermion path can also be simulated efficiently on a classical computer~\cite{TerhalDiVincenzo2002}, so this family serves to validate circuits and offers no quantum advantage.

\begin{figure}[htp]
\centering\includegraphics[width=0.9\linewidth]{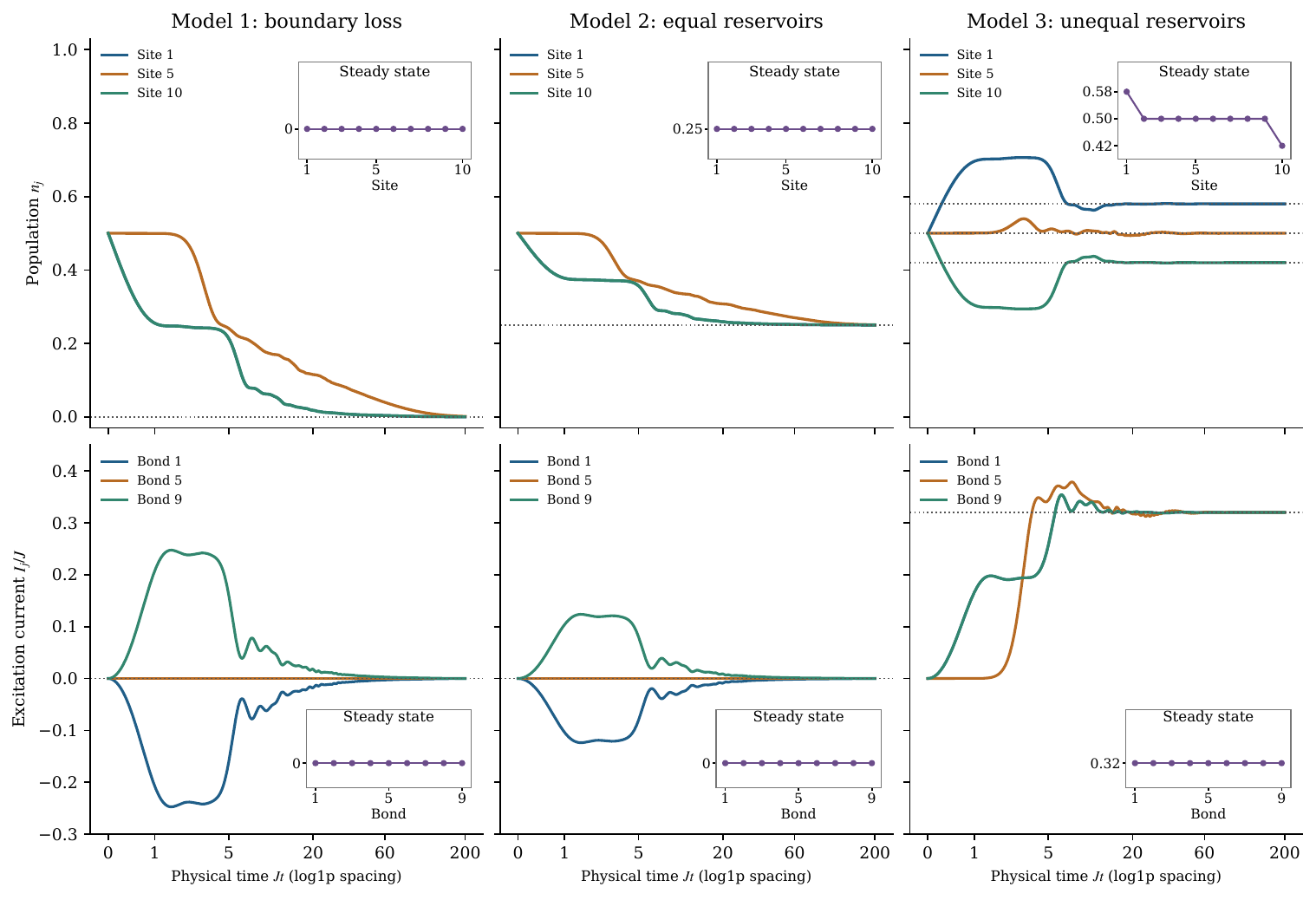}
\caption{Exact continuous-time references for the matched ten-site models. Populations at sites 1, 5, and 10 and currents on bonds 1, 5, and 9 approach their stationary values. Insets show the full stationary profiles. Time is displayed with $\log(1+Jt)$ spacing and physical-time labels.}\label{fig:dynamics}
\end{figure}

\Cref{fig:dynamics} shows relaxation from the same half-filled mixture
toward three distinct stationary targets computed using the above covariance method. Model 1 loses all excitations,
whereas Model 2 approaches uniform population $0.25$; both have vanishing
stationary currents. Model 3 instead approaches endpoint populations
$0.58$ and $0.42$, bulk population $0.5$, and a uniform current
$I_*/J=0.32$. The delayed response of the central observables and the transient
oscillations illustrate how the boundary perturbations propagate
through the chain. Although the initial mixture already has Model 3's stationary bulk
populations, its current develops from zero to $I_*/J=0.32$ as the
reservoirs establish transport through the chain.

\section{From Lindblad dynamics to executable circuits}
\label{sec:circuits}
\subsection{Coherent shared-label dilation}
For a time step $\tau$, introduce bath labels $0,1,\ldots,m$ and dimensionless blocks
\begin{equation}
 K_H=\tau\proj0_a\otimes H,\qquad
 K_\alpha=\sqrt\tau\left(\ket\alpha\bra0_a\otimes V_\alpha+
 \ket0\bra\alpha_a\otimes V_\alpha^\dagger\right).
\end{equation}
The unsplit unitary $U_{\rm dil}=\exp[-i(K_H+\sum_\alpha K_\alpha)]$ defines Stinespring dilation,
\begin{equation}
 \Phi_\tau(\rho)=\tr_a[U_{\rm dil}(\proj0_a\otimes\rho)U_{\rm dil}^\dagger]
 =\rho+\tau\Li(\rho)+O(\tau^2).
 \label{eq:dil}
\end{equation}
The dissipative angles scale as $\sqrt\tau$, while system angles scale as $\tau$~\cite{DingLiLin2024}. We use the ordered Lie construction
\begin{equation}
 U_{\rm Lie}=e^{-iK_m}\cdots e^{-iK_1}e^{-iK_H},
 \label{eq:lie}
\end{equation}
with operators acting from right to left and the shared bath discarded after the complete step. Both the dilation and its ordered implementation are first-order approximations to the continuous generator. The extension to Strang splitting or higher order trotter is straightforward.

Model 1 has three active labels encoded in two bath qubits: $\ket0_a=\ket{00}$, $\ket1_a=\ket{01}$, and $\ket2_a=\ket{10}$, in bit order $\ket{a_Ra_L}$. Models 2 and 3 have five active labels and require three bath qubits in the literal binary shared-label construction, while the conditional implementation can reuse two endpoint bath wires. Bath reset between independent jump factors would implement a different channel from Eq.~\eqref{eq:lie}.

\subsection{Removing controls and using feed-forward}
Building quantum channels from measured and reused ancillas is well established in circuit quantum electrodynamics~\cite{Shen2017Channels,Cai2021ArbitraryChannels}. In the shared-label dilation, the bath can only move away from the reference label, and this one-way structure allows conditional execution. Because the bath starts in label zero, the first system factor reduces to the unconditional unitary $e^{-i\tau H}$, and the first jump factor needs no control on the other, still empty, labels. Once jump $\alpha$ has occurred, no later factor couples its label. Measuring whether that label is occupied therefore removes only coherences between sectors that the final partial trace discards anyway. The circuit applies the next jump factor only if the bath is still in the reference label and skips all remaining factors otherwise. The reduced channel is exactly the shared-label Lie channel (Appendix~\ref{app:kraus}).

Figure~\ref{fig:implementations}(a) shows the literal controlled circuit and Fig.~\ref{fig:implementations}(b) its reset-aware version. A coherent compiler that knows the bath input could remove the same controls, so the coherent baseline in our resource comparison is already stripped of them. Specifically, for $N=10$, the Hamiltonian is split into two disjoint bond layers,
\begin{equation}
 U_H(\tau)=e^{-i\tau H_B}e^{-i\tau H_A},
\end{equation}
where $H_A$ acts on $(1,2),(3,4),\ldots,(9,10)$ and $H_B$ acts on the intervening bonds. Each bond uses an exchange gate
\begin{equation}
 B(\theta)=\exp[-i\theta(XX+YY)/4],\qquad \theta_H=2J\tau.
 \label{eq:exchange}
\end{equation}
The Model 1 bath angle is $2\sqrt{\Gamma\tau}$. In the circuit drawings, each pair of gate parameters gives the exchange angle and a phase is fixed at zero. The even/odd split adds first-order Hamiltonian discretization error, included in all numerical mean-channel comparisons.

\subsection{Rate-weighted randomized dissipation}
We use randomized jump selection to reduce the number of bath
interactions in each preparation step. The coherent shared-label
construction retains quantum information about the jump label, while
its dynamic implementation uses measurement and feed-forward to
condition subsequent interactions. Instead, we choose the active
boundary jump classically before execution and implement only that
interaction. This follows the randomized Lindblad-simulation approach
of Ref.~\cite{chen2025}. The Hamiltonian layers remain deterministic and
only the dissipative part is sampled. 

At each step, select a jump $\alpha$ with probability $w_\alpha>0$
and use the compensated operator
$\widetilde V_\alpha=V_\alpha/\sqrt{w_\alpha}$. Since the dissipator
is quadratic in its jump operator,
\begin{equation}
 \sum_\alpha w_\alpha\D[\widetilde V_\alpha]
 =\sum_\alpha\D[V_\alpha].
\end{equation}
Thus, probability compensation recovers the intended dissipative
generator upon averaging. For Models 2 and 3, we choose probabilities
proportional to the physical jump rates,
\begin{equation}
 (w_{L,+},w_{L,-},w_{R,+},w_{R,-})
 =\tfrac12(p_L,1-p_L,p_R,1-p_R).
 \label{eq:weights}
\end{equation}
Zero-rate branches are omitted. Model 1 therefore samples only the
left and right loss channels, each with probability $1/2$. With these
weights, every selected jump has the same compensated amplitude
$\sqrt{2\Gamma}$, giving the common bath exchange angle
\begin{equation}
 \theta_{\rm bath}=2\sqrt{2\Gamma\tau}.
 \label{eq:angle}
\end{equation}

\begin{figure}[!htbp]
\centering
\setlength{\abovecaptionskip}{4pt}
\setlength{\belowcaptionskip}{0pt}

\begin{minipage}[t]{0.70\textwidth}
\vspace{0pt}
\centering
{\small\bfseries (a) Coherent\par}
\includegraphics[
  width=\linewidth,
  height=0.25\textheight,
  keepaspectratio
]{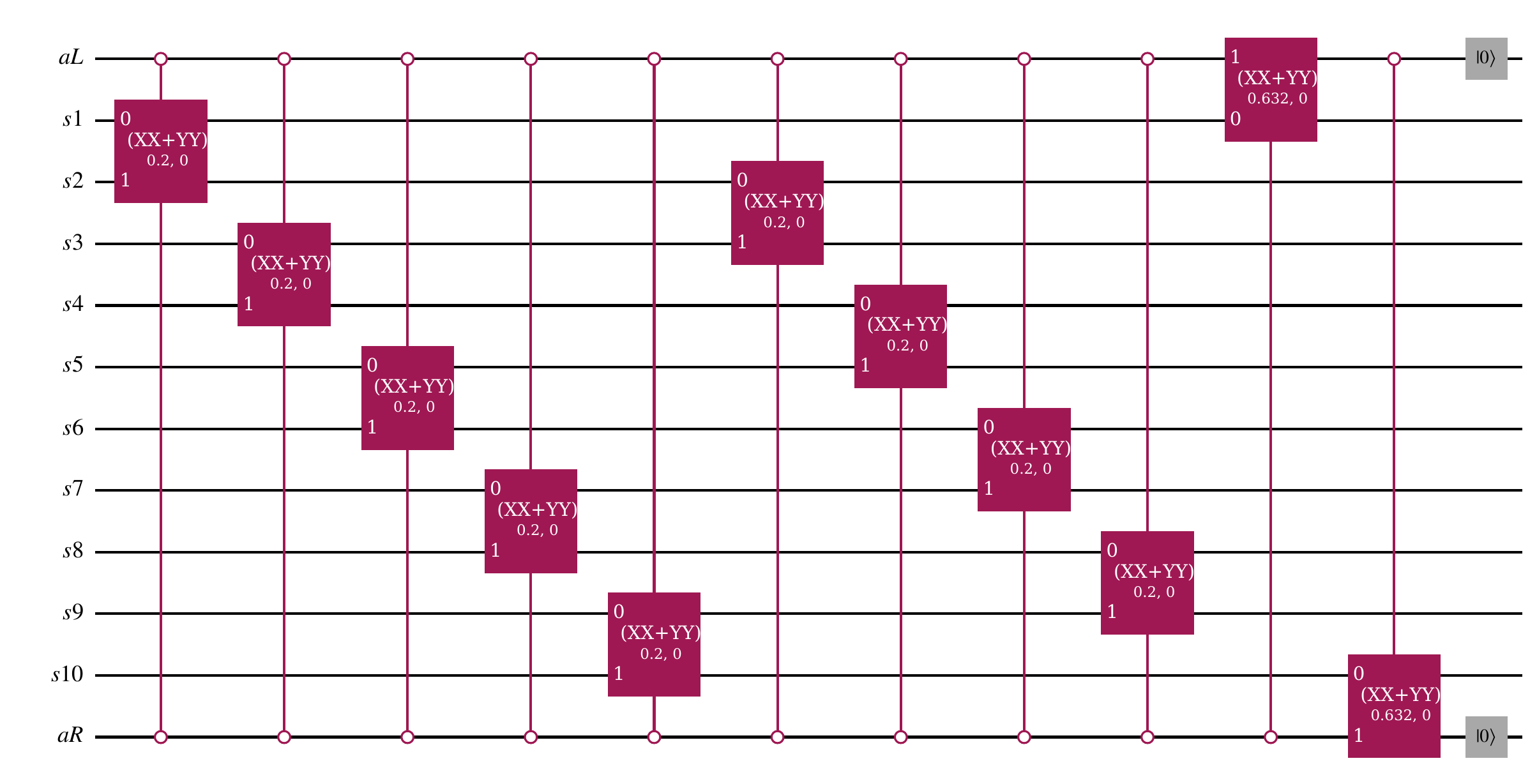}
\end{minipage}\hfill
\begin{minipage}[t]{.28\textwidth}
\vspace{0pt}
\centering
{\small\bfseries (b) Dynamic\par}
\includegraphics[
  width=\linewidth,
  height=0.25\textheight,
  keepaspectratio
]{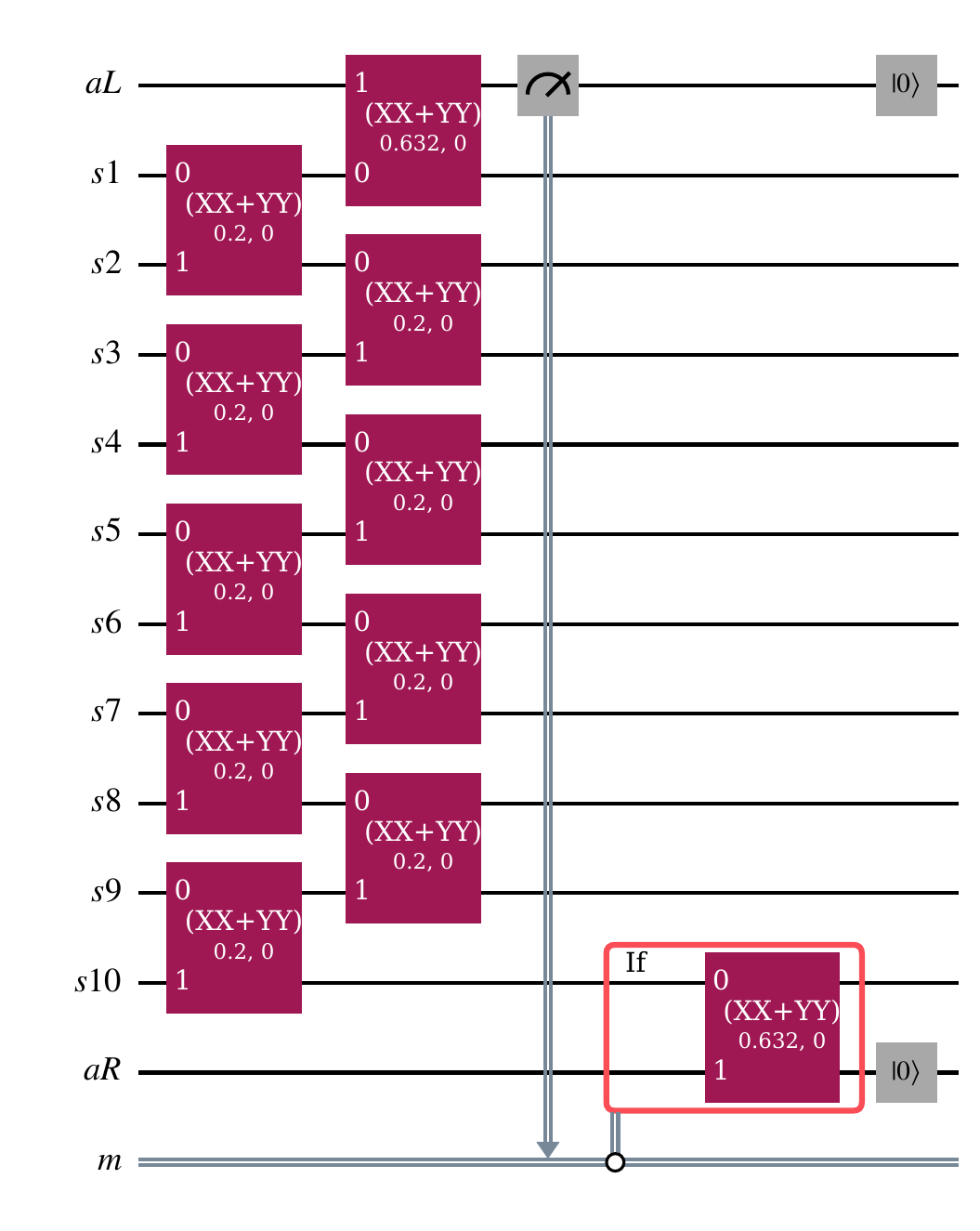}
\end{minipage}

\par\vspace{3pt}
\begin{minipage}{0.66\textwidth}
\centering
{\small\bfseries (c) Randomized\par}
\includegraphics[
  width=\linewidth,
  height=0.45\textheight,
  keepaspectratio
]{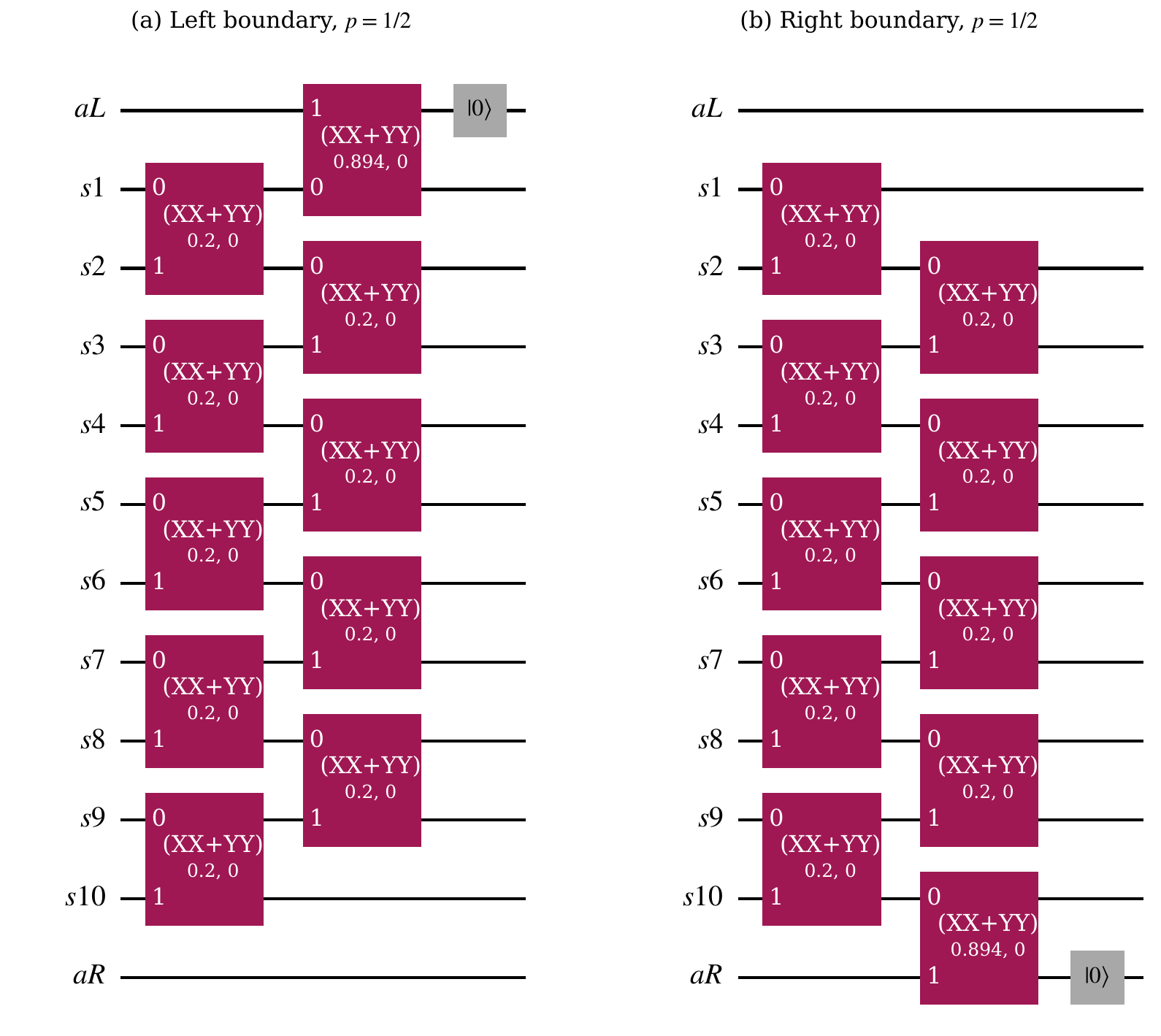}
\end{minipage}
\caption{Three implementations of one Lie-Trotter step for the ten-site
boundary-loss chain. (a) Literal coherent shared-label dilation: open
controls select zero-valued bath wires. (b) Reset-aware dynamic circuit:
the right bath interaction is executed only when the measured left-bath
outcome is zero. (c) Randomized circuit: the left or right boundary is
selected with probability $1/2$, and only the active bath is reset.
The bath wires are initialized jointly in $\ket{00}$. The bath exchange angle is
$2\sqrt{\Gamma\tau}$ in (a) and (b), and $2\sqrt{2\Gamma\tau}$ in (c).
The branch probabilities shown in (c) are distinct from the reservoir
populations, which are zero in this loss-only model.}
\label{fig:implementations}
\end{figure}

Each step applies the two Hamiltonian bond layers at their original
strength, followed by the selected boundary interaction. Loss is
implemented by an exchange with a bath qubit initialized in $\ket0$;
surrounding this exchange with $X$ gates on the system endpoint
implements pumping. The active bath is then reset, with no
postselection. Two endpoint-local bath wires give an $N+2$-qubit
layout with one bath interaction and one reset per step.
Figure~\ref{fig:implementations}(c) shows the two Model 1 branches.

Averaging over the selected jumps gives
\begin{equation}
 \overline\Phi_\tau
 =\sum_\alpha w_\alpha\Phi_{\alpha,\tau}
 =\mathcal I+\tau\Li+O(\tau^2).
\end{equation}
The randomized and shared-label constructions therefore reproduce
the same Lindblad generator to first order, although their
finite-step channels generally differ.

Randomization is particularly attractive when many jump interactions
would otherwise be executed in each step, or when maintaining a
shared jump label requires costly nonlocal controls. Here, the number
of boundary jumps is fixed at two or four, so the benefit is a
reduction in bath operations and control overhead rather than an
improved asymptotic scaling with chain length. The Hamiltonian
layers still require $O(N)$ gates per step. Moreover, estimating
observables requires averaging over independently sampled jump
sequences. We therefore assess the circuit savings together with
the preparation-step count, finite-step bias, and trajectory-sampling
requirements at the chosen accuracy.

\subsection{Complete randomized preparation procedure}
Overall, the circuit is specified by the reservoir populations, the schedule $\{\tau_k\}_{k=0}^{M-1}$, and a sampled sequence of jump labels. We summarize the implementation in the following steps, 
\begin{enumerate}
 \item Initialize the system in the prescribed state. Initialize the endpoint bath wires in $\ket0$.
 \item For each $k=0,\ldots,M-1$, apply the odd-bond and then the even-bond system layers with exchange angle $2J\tau_k$. Independently sample a jump label $\alpha$ using Eq.~\eqref{eq:weights}.
 \item Apply the selected endpoint exchange with angle $2\sqrt{2\Gamma\tau_k}$. For a pump label, surround the exchange with $X$ gates on the system endpoint. Reset the active bath before its next use. No bath outcome is postselected.
 \item At the output, measure all populations in the $Z$ setting and all currents using the two alternating $X/Y$ settings. Repeat each sampled jump sequence for $S$ shots per setting, average unconditionally, and average over $R$ independent sequences.
\end{enumerate}
The label sequence can be drawn before execution. It determines the circuit, while the initial-state sampling and bath outcomes implement the conditional quantum channel within each shot. The continuation test is a separate ideal validation of the schedule, not part of the preparation circuit.

\subsection{Reproducible one-step compilation}
\label{sec:compile-one}
Table~\ref{tab:compile} compares three implementations of one Model 1
step for $N=10$, $J=\Gamma=1$, and $\tau=0.1$. The coherent baseline
removes controls that are redundant for the known incoming bath state
$\ket{00}$, leaving only the control that conditions the right bath
exchange on $a_L=0$. The dynamic implementation replaces this control
with a measurement of $a_L$ and conditional execution of the local
right exchange. The randomized implementation instead applies one
compensated boundary exchange per step.

We compile against the \texttt{ibm\_phoenix} using Qiskit 2.5.2 and Qiskit IBM Runtime 0.49.0. The compilation uses \texttt{XXPlusYYGate(theta,0)}, the native gate basis \texttt{rz,sx,x,cz}, optimization level 3, transpiler seed 0, SABRE routing, together with the captured \texttt{ibm\_dynamic\_circuits} translation plugin. CZ connectivity is restricted to adjacent pairs on this chain. 

\begin{table}[tb]
\centering\small
\caption{One-step Model 1 resources compiled against\texttt{ibm\_phoenix}. All implementations use the same physical line.}
\label{tab:compile}
\begin{tabular}{lrrrrr}\toprule
Implementation & CZ & SX & RZ & X & Resets / measurements\\\midrule
Coherent, redundant controls removed & 81 & 188 & 146 & 13 & 2 / 0\\
Conditional dynamic & 22 & 88 & 94 & 0 & 2 / 1\\
Randomized branch (left or right) & 20 & 80 & 85 & 0 & 1 / 0\\
\bottomrule
\end{tabular}
\end{table}
The coherent implementation requires 81 CZ gates, compared with 22
for conditional execution and 20 for a randomized branch. The
randomized circuit also reduces the bath resets from two to one
and requires no explicit jump-label measurement. Its
trajectory-sampling cost is assessed separately. The coherent CZ
count is unchanged for transpiler seeds 1, 2, and 29 at optimization
level 3, and for seed 0 at optimization level 2. Routing changes the coherent circuit's final logical-to-physical
mapping, whereas the dynamic and randomized circuits retain their
initial mappings. For more details on the physical layouts and Model2/3 constructions, see Appendix~\ref{app:one-step-compilation}.

\section{Variable time steps for stationary observables}
\label{sec:schedule}
\subsection{Discrete mixing and stationary bias}

Our objective is to prepare stationary populations and currents, rather
than reproduce the full transient dynamics. A finite time step can
therefore be useful even when it poorly approximates the continuous
evolution over that interval. What matters is whether the resulting
sequence brings the measured observables close to their stationary
targets.

Two effects enter this comparison: relaxation of the initial state and
the displacement of the circuit's stationary state from the physical
target. These effects are related through the sensitivity of a channel's
fixed point to perturbations of its dynamics~\cite{szehr2013}.
Let $C_*$ be the stationary covariance of the continuous Lindblad
equation, and write the mean covariance map of one randomized
Lie-Trotter step as
\begin{equation}
 \overline F_\tau(C)=\mathcal M_\tau(C)+Q_\tau,
\end{equation}
where $\mathcal M_\tau$ is linear. Define
\begin{equation}
 \overline C_0 =C(0),\qquad
 \overline C_{k+1}=\overline F_{\tau_k}(\overline C_k),\\
 e_k=\overline C_k-C_*,
 \qquad
 \delta_\tau=\overline F_\tau(C_*)-C_*.
\end{equation}
Here $\delta_\tau$ measures how much one circuit step changes the
covariance, even when its input is already the desired target.
The error, therefore, obeys
\begin{equation}
 e_{k+1}=\mathcal M_{\tau_k}(e_k)+\delta_{\tau_k}.
\end{equation}
For
$\mathcal P_{m:k}=\mathcal M_{\tau_{m-1}}\cdots\mathcal M_{\tau_k}$
and $\mathcal P_{k:k}=\mathcal I$, iteration gives
\begin{equation}
 e_M=\mathcal P_{M:0}(e_0)
 +\sum_{k=0}^{M-1}
 \mathcal P_{M:k+1}(\delta_{\tau_k}).
 \label{eq:discreteerror}
\end{equation}
The first term is the remaining initial error and the second is the sum
of the departures from the target introduced by individual steps,
each propagated through the subsequent circuit.
This identity follows directly from the affine map and requires no
small-step expansion.

For Model 1, $C_*=0$, while for Model 2, $C_*=\tfrac14 I$.
Both are preserved by the system exchange layers and the averaged
boundary map, so $\delta_\tau=0$ for every step. Scheduling can change
their relaxation without introducing a stationary bias. Target
preservation alone, however, does not guarantee that a chosen step mixes.

For Model 3, the unequal reservoirs sustain a nonzero stationary current, and the finite-step map generally does not preserve $C_*$. If a fixed step is mixing, with $\rho(\mathcal M_\tau)<1$, its stationary covariance
$C_{\tau,*}$ satisfies
\begin{equation}
 C_{\tau,*}-C_*
 =(\mathcal I-\mathcal M_\tau)^{-1}\delta_\tau.
\end{equation}
Repeating that step removes the initial-state dependence but leaves
this stationary bias, reflecting the distinction between relaxation
and single-step errors in digital open-system
simulation~\cite{WangZhangLi2022}.

These observations motivate testing larger steps during the initial
relaxation and smaller steps near the output for the driven model.
They do not guarantee that such a schedule outperforms a constant step.
We determine the benefit numerically by propagating the mean covariance
through each candidate sequence and checking the populations and currents at the output and throughout the continuation window defined below.

\subsection{Schedule family and acceptance criterion}
We choose the time steps offline to reduce the number of circuit steps
needed to prepare stationary populations and currents within a prescribed tolerance. We use the warped-cosine family
\begin{equation}
 \tau_k=\tau_{\min}+\frac{\tau_{\max}-\tau_{\min}}2
 \left[1+\cos\left(\pi\left(\frac{k}{M-1}\right)^q\right)\right],
 \quad k=0,\ldots,M-1,
 \label{eq:schedule}
\end{equation}
which decreases from $\tau_{\max}$ to $\tau_{\min}$ over $M$ steps.
The exponent $q$ controls when the reduction occurs: $q<1$ shifts it
toward the beginning, while $q>1$ delays it. Constant steps are included
when $\tau_{\min}=\tau_{\max}$. Cosine decay is also used in
learning-rate scheduling~\cite{loshchilov2017}, and nonuniform time
steps have been studied in adaptive unitary
Trotterization~\cite{zhao2023}. Here the entire sequence is selected
before execution, using the stationary observables as the optimization
target.

We assess preparation accuracy through the largest error among the
site populations and bond currents. Let $\overline n_j^{(k)}$ and
$\overline I_j^{(k)}$ denote their mean values after $k$ circuit steps,
and let $n_{j,*}$ and $I_{j,*}$ be the corresponding stationary targets.
We define
\begin{equation}
 d_k=\max\left\{
 \max_{1\le j\le N}
 \left|\overline n_j^{(k)}-n_{j,*}\right|,
 \max_{1\le j<N}
 \frac{\left|\overline I_j^{(k)}-I_{j,*}\right|}{J}
 \right\}.
 \label{eq:distance}
\end{equation}
The current errors are normalized by $J$ so that both terms are
dimensionless. It controls these observables but does not
certify the agreement of the full density operator
(Appendix~\ref{app:scope}).

We allocate the total ideal error tolerance of $0.02$ between a mean
preparation allowance of $0.016$ and a trajectory-sampling allowance
of $0.004$. A candidate schedule is accepted only if
$d(\overline C_M,C_*)\le0.016$ and the same inequality holds at every
node of a continuation that repeats the final step for at least
$10/J$. This continuation checks that the output is not merely a
transient crossing of the tolerance. It is evaluated classically and
adds no gates to the preparation circuit.

For the first-order scaling study, we select constant and warped-cosine
schedules using a reproducible offline search with prescribed parameter
ranges and a fixed optimization budget. During selection, we impose
the slightly tighter mean-error threshold
$0.995\times0.016=0.01592$ at the preparation output and every
continuation node. Each retained schedule is then independently
verified by direct mean-covariance propagation against the stated
$0.016$ acceptance criterion.

The reported preparation costs characterize the schedules obtained
by this search procedure; they do not establish minimum achievable
step counts. Additional optimization effort or alternative schedule
parameterizations may yield further reductions. The search settings
are given in Appendix~\ref{app:repro}. Trajectory-sampling errors are
evaluated separately using independent path replays.

\section{Scaling of stationary-observable preparation}
\label{sec:results}

We study how the preparation cost changes with the number of system
qubits for the first-order randomized Lie-Trotter circuit. The three
models listed in Table~\ref{tab:models} have been studied with default parameters as described in Section~\ref{sec:models}. We consider
$N=2,4,6,8,10,15,20,30,40,50,60,80,100$. The comparisons
concern the site populations and bond currents. 

\subsection{Preparation-step scaling} 
At each model and size we compare a fixed step $J\tau=0.05$, a searched
constant step, and a schedule from the warped-cosine family. The circuit
construction and acceptance criterion are common to all three methods:
the mean error must be at most $0.016$ at the
preparation output and at every node of a continuation that repeats the
final step for at least $10/J$. The continuation is evaluated classically
and does not enter the preparation-step count $M$. This gives 39
model-size cases and 117 accepted preparations. The constant and warped-family entries are selected by the prescribed offline search protocol. Their step counts quantify the preparation costs achieved within the declared optimization
budget.

\begin{figure}[!htbp]
\centering
\includegraphics[width=\linewidth]{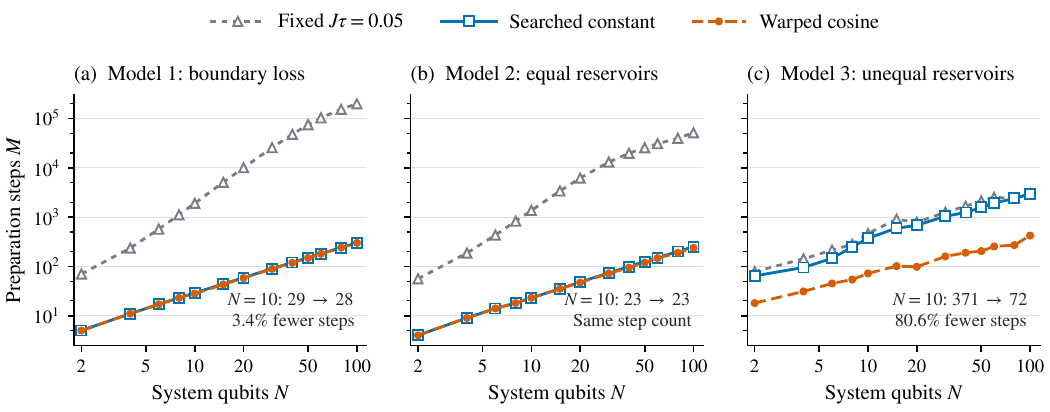}
\caption{Preparation steps versus system size for the first-order
randomized circuit. All 13 computed sizes are shown for
(a) Model 1, (b) Model 2, and (c) Model 3. The methods are a fixed step
$J\tau=0.05$, a searched constant step, and the warped-cosine family,
which includes constant schedules. Coincident square and circular
markers indicate equal counts. The annotations compare searched
constant and warped-family counts at $N=100$. Both axes are logarithmic;
lines connect computed points.}
\label{fig:scalingsteps}
\end{figure}

Figure~\ref{fig:scalingsteps} separates the improvement from choosing a
larger constant step from the additional improvement obtained by varying
the steps. In Models 1 and 2, choosing a suitable constant step accounts
for most of the reduction relative to $J\tau=0.05$. The selected
warped-family member is exactly the searched constant schedule at seven
of the thirteen sizes for Model 1 and six sizes for Model 2. Where the
search finds shorter schedules, the additional reduction is at most
$3.4\%$ and $6.0\%$, respectively. At $N=100$, both searches retain
300 steps for Model 1, while the counts decrease from 250 to 237 for Model 2. This behavior is consistent with the
target preservation discussed above: these models admit large steps
without a stationary bias that requires refinement near the output.

For Model 3, nonuniform steps give a larger reduction across the whole
size range. The ten-site preparation uses 72 scheduled steps instead of
371 searched constant steps. At $N=100$, the corresponding counts are
422 and 2939, a reduction of $85.6\%$. For the tested sizes $N\ge20$,
the reductions relative to the searched constant baseline range from
$84.7\%$ to $88.7\%$. Thus the principal benefit for the driven model
persists as the chain grows, whereas the additional scheduling gains
are modest for the two target-preserving models.

\begin{figure}[!htbp]
\centering
\includegraphics[width=\linewidth]{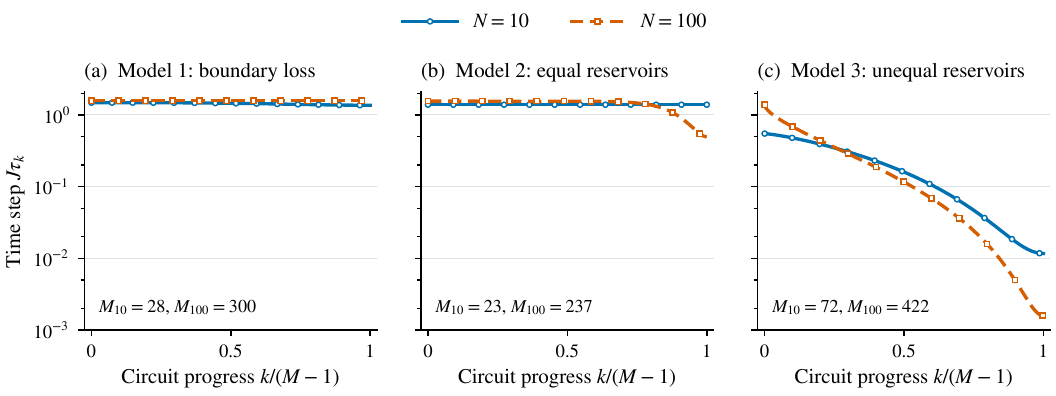}
\caption{Selected warped-family schedules at $N=10$ and $100$ for the
three models. Circuit progress is normalized by $M-1$ to compare
preparations of different lengths; the ordinate is logarithmic.
Each curve uses the full sequence, with markers shown at a subset
of steps for legibility. The annotated $M_{10}$ and $M_{100}$ are the
respective preparation-step counts. Constant schedules are retained for
Model 2 at $N=10$ and Model 1 at $N=100$, while the driven Model 3 uses
substantial refinement at both sizes.}
\label{fig:scalingprofiles}
\end{figure}

The schedule profiles in Fig.~\ref{fig:scalingprofiles} illustrate this
distinction. Models 1 and 2 retain large steps throughout the preparation,
with a constant member selected for Model 2 at $N=10$ and for Model 1 at
$N=100$. Model 3, instead, decreases its
step size substantially before the output. At $N=10$ the steps range
from $J\tau_0=0.5480$ to $J\tau_{M-1}=0.01169$; at $N=100$ they range
from $1.3801$ to $0.001592$. These profiles combine early relaxation at
larger steps with final refinement to limit the driven target's
finite-step bias. The acceptance of each sequence is established by
direct propagation of its mean channel.

Step count and physical evolution time provide different comparisons.
For ten-site Model 1, scheduling saves one step while slightly increasing the physical time, from $JT=40.14$ to $40.19$.
For ten-site Model 3, the physical preparation time decreases from
$JT=23.63$ to $14.86$, while its step count decreases from 371 to 72.
The cost reduction, therefore, reflects a change in the sizes and
distribution of the steps, as well as the total evolution time.
The reported curves describe the chosen initial preparations, local
accuracy criterion, and bounded searches over the computed size range;
they do not establish asymptotic mixing laws. Native compilation and
statistical sampling determine how these step reductions translate
into practical resource savings.

\subsection{IBM-Phoenix native gate counts and circuit depth} 
We compile the complete selected warped-family preparations using the
Phoenix target and the native gate set specified in
Sec.~\ref{sec:compile-one}. The resource counts include initial-state
preparation, bath resets, and terminal $Z$ readout.

The initial mixture is prepared by applying $H$ and measuring each
system qubit, with the outcomes ignored. In a pump branch, an $X$ gate prepares the active bath in $\ket1$ before the exchange; loss branches use $\ket0$. Only the active bath is reset after the interaction. This bath preparation realizes the same reduced pump channel as conjugating a loss interaction by endpoint $X$ gates. The reported counts refer to the implemented bath-preparation form.

\begin{figure}[!htbp]
\centering
\includegraphics[width=\linewidth]{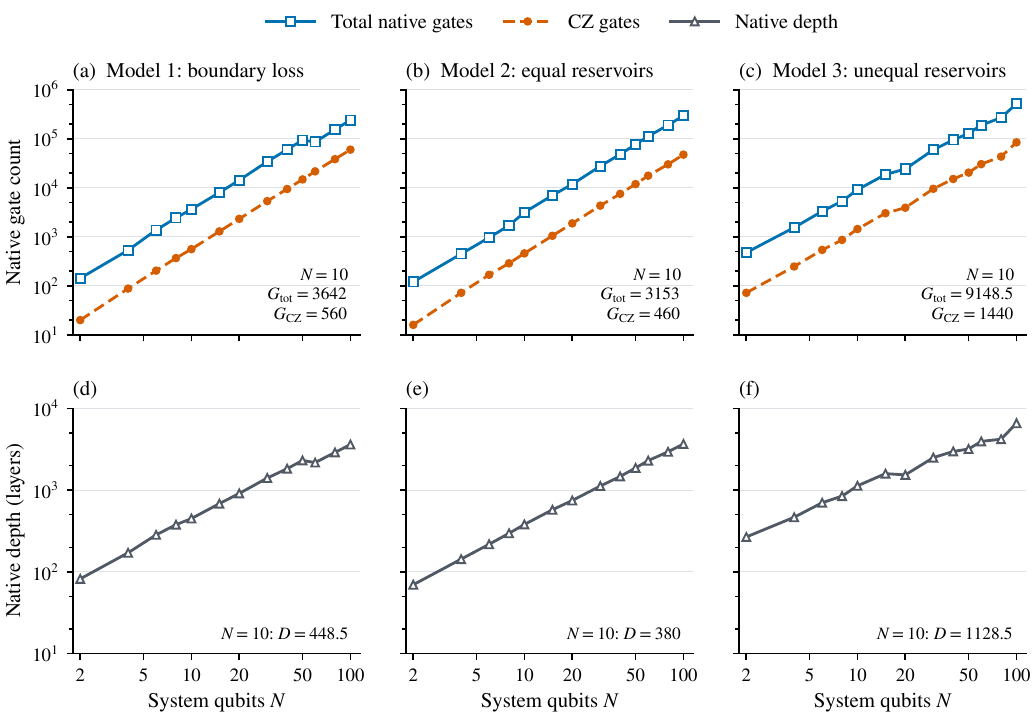}
\caption{Native resources of the selected warped-family preparations on
the \texttt{ibm\_phoenix} target. Top row: total native gate counts and their CZ component. Bottom row: compiled instruction dependency depth. Columns correspond to the three models, all initialized in the half-filled product mixture. Total gates include $R_Z$, SX, $X$, and CZ; measurements and resets are excluded from gate counts and included in depth. Points show means over jump-path seeds 29 and 30, and bands span the two observed values. Annotations highlight $N=10$. Both axes are logarithmic, with lines connecting the 13 computed sizes. All curves refer to the selected warped-family circuits. Resources include initialization and terminal $Z$ readout and are reported per circuit, before trajectory and measurement-shot multipliers.} \label{fig:nativeresources}
\end{figure}

Figure~\ref{fig:nativeresources} reports the CZ count, total native gate
count, and compiled depth of these preparations. We define
\begin{equation}
 G_{\mathrm{tot}}
 =G_{\mathrm{CZ}}+G_{\mathrm{SX}}+G_{\mathrm{RZ}}+G_X,
 \label{eq:nativetotalgates}
\end{equation}
including the virtual $R_Z$ rotations. Measurements and resets are
counted separately from gates but contribute to the instruction dependency
depth, along with initialization and terminal $Z$ readout.
Converting this unweighted depth to an execution time requires native
gate durations and reset latency. Each selected schedule is compiled
for jump-path seeds 29 and 30; the figure shows their means and observed
ranges. Trajectory-sampling accuracy is assessed separately.

For every compiled preparation shown, the CZ count satisfies
\begin{equation}
 G_{\mathrm{CZ}}=2NM.
 \label{eq:nativeczscaling}
\end{equation}
Each step contains $N-1$ system exchanges and one boundary exchange,
each costing two CZ gates in these compilations. The difference between
$G_{\mathrm{tot}}$ and $G_{\mathrm{CZ}}$ is the native single-qubit
gate overhead. Both quantities are obtained from complete-circuit
compilation, so the total count includes optimizations associated with
the selected angles and gates at step boundaries.

At $N=10$, Models 1, 2, and 3 require, respectively, 560, 460, and 1,440 CZ gates, with mean total gate counts of 3,642, 3,153, and 9,148.5. Their mean compiled depths are 448.5, 380, and 1,128.5 layers. The total gate count and depth also depend on the native single-qubit simplifications available at the selected angles. For example, the selected Model 1 preparation at $N=100$ uses $J\tau=\pi/2$, for which the bulk exchange is Clifford.

For the driven Model 3 at $N=100$, the selected circuit uses
84,400 CZ gates and 515,750.5 total native gates, with a mean depth of 6,583. These are resources for an individual preparation and readout circuit. Logical rotation-synthesis costs and the statistical workload for estimating the observables provide separate resource measures.

\subsection{Trajectory counts and finite-shot measurement estimates}
\label{sec:trajectoryshots} 
The randomized preparation requires two statistical resources: $R$
independent jump paths and $S$ measurement shots per path, basis, and
checked time. For each fixed path, covariance propagation gives the
conditional populations and currents, averaging the initial mixture and
bath-reset outcomes analytically. We first determine a sufficient tested
trajectory count from these conditional expectations, then estimate the
measurement repetitions needed at that count. Throughout this analysis,
the error allocation is $0.016$ for mean preparation and $0.004$ for
combined trajectory and measurement statistics, giving a total ideal
allowance of $0.02$.

For each selected schedule, we replay independent path ensembles with
seeds 29, 30, and 31. Let $x^{(r)}_{a\ell}$ be the conditional expectation of the population or normalized current $a$ on path $r$ at the checked node $\ell$, and let $\mu_{a\ell}$ be the exact mean of the same digital channel. The empirical path mean $\overline x_{a\ell}$ and the unbiased across-path variance $V_{a\ell}$ define
\begin{equation}
 \Delta_R=\max_{a,\ell}|\overline x_{a\ell}-\mu_{a\ell}|,
 \qquad
 u_R=2\max_{a,\ell}\sqrt{V_{a\ell}/R}.
 \label{eq:trajectory_empirical}
\end{equation}
The checks cover all $N$ populations and $N-1$ normalized bond currents,
at the preparation output and at every node of the constant-final-step
continuation for at least $10/J$. We require $\Delta_R\le0.004$,
$u_R\le0.004$, and a maximum sampled discrepancy from the physical
stationary target of at most $0.02$, independently in all three replays.
The reported $R$ is the first common passing prefix on the tested grid,
which doubles from 128 and includes the additional reference count
16\,384. It counts paths in one replay; the three validation ensembles
are not pooled. This is an empirically sufficient tested count, rather
than a certified minimum.

To estimate $S$, we use the conditional single-shot variances of the
measured outcomes. At checked node $\ell$, write
$n_{j\ell}^{(r)}$ and $\iota_{j\ell}^{(r)}=I_{j\ell}^{(r)}/J$
for the population and normalized current on path $r$.
Their path-averaged variance coefficients are
\begin{equation}
 \overline v_{n_j,\ell}
 =\frac1R\sum_{r=1}^{R}
 n_{j\ell}^{(r)}\bigl(1-n_{j\ell}^{(r)}\bigr),
 \qquad
 \overline v_{\iota_j,\ell}
 =\frac12\left[
 1-\frac1R\sum_{r=1}^{R}\bigl(\iota_{j\ell}^{(r)}\bigr)^2
 \right].
 \label{eq:conditional_shot_variance}
\end{equation}
The notation $\overline v_{a\ell}$ denotes the corresponding
coefficient for observable $a$.
One $Z$ setting measures all populations. Two alternating $X/Y$ settings
provide the correlators for all bond currents, with $S$ shots in each
setting; the current coefficient above combines these independent
measurements for the number-conserving XX states used here. The estimated
variance of an ensemble mean is
\begin{equation}
 \widehat{\operatorname{Var}}(\widehat x_{a\ell})
 =\frac1R\left(V_{a\ell}+\frac{\overline v_{a\ell}}S\right).
 \label{eq:joint_sampling_variance}
\end{equation}
We select the smallest value $S_{\mathrm{est}}$ on the shot grid
$1,2,4,8,16,24,32,64,\ldots$ for which twice this estimated standard
error is at most $0.004$ for every observable, checked node, and replay.
Equivalently, before grid rounding,
\begin{equation}
 S\ge\max_{a,\ell,\,\mathrm{seed}}
 \frac{\overline v_{a\ell}}
      {R(0.004/2)^2-V_{a\ell}},
 \label{eq:shot_estimate}
\end{equation}
with a positive denominator wherever $\overline v_{a\ell}>0$.
Increasing $S$ reduces measurement noise but leaves the trajectory
variance term unchanged. These are moment-based shot estimates;
they do not establish an observed finite-shot acceptance threshold.

\begin{figure}[!htbp]
\centering
\includegraphics[width=\linewidth]{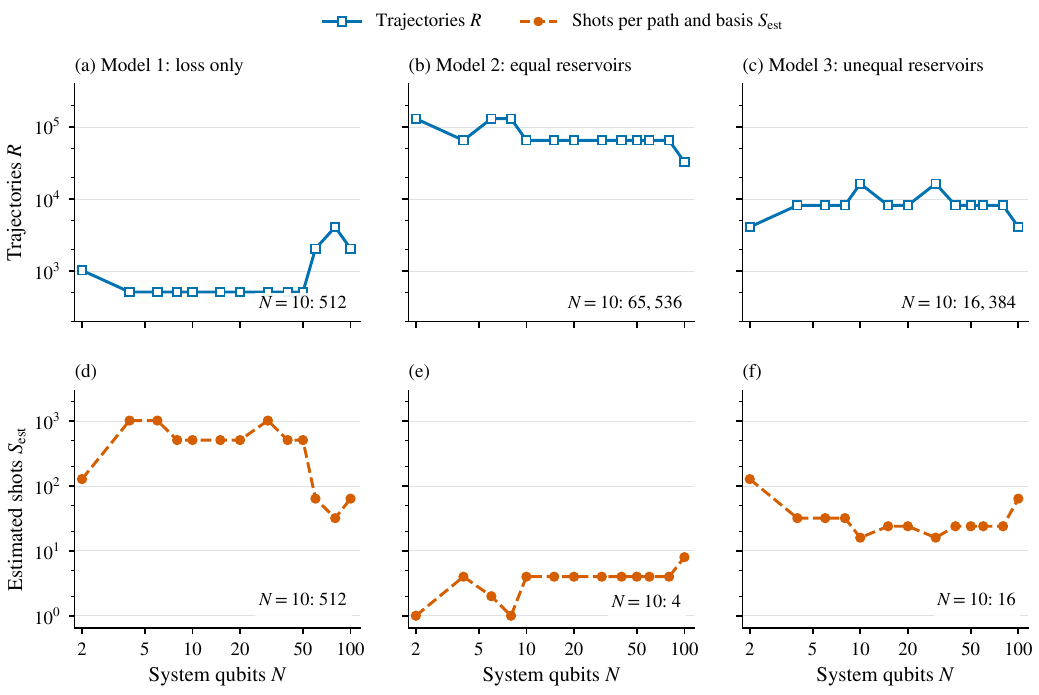}
\caption{Statistical resources for the selected warped-family
preparations, starting from the common half-filled mixture and using
the $0.004$ statistical allowance. Top row: trajectory counts $R$
passing the sampled continuation-window checks independently in all
three replay seeds. Bottom row: estimated shots $S_{\mathrm{est}}$
per trajectory, measurement basis, and checked time at those counts.
Columns correspond to Models 1--3; annotations highlight $N=10$.}
\label{fig:trajectoryshotresources}
\end{figure}

Figure~\ref{fig:trajectoryshotresources} shows $R$ and $S_{\mathrm{est}}$
separately. At $N=10$, Models 1, 2, and 3 require tested trajectory
counts of 512, 65\,536, and 16\,384, respectively; the
corresponding shot estimates are 512, 4, and 16 per path and basis. At $N=100$, the trajectory counts are 2\,048, 32\,768, and 4\,096, with estimated shot counts 64, 8, and 64. The different trends reflect both the variation between jump paths and the remaining conditional measurement variance. Consequently, reducing the preparation-step count does not by itself determine either statistical resource.

\subsection{Logical \texorpdfstring{$T$}{T}-gate estimates for fault-tolerant circuits}
\label{sec:logicalt}
We estimate the non-Clifford cost of the same selected warped-family
preparations by expressing their complete compiled circuits over
Clifford+$T$. The native CZ, SX, and $X$ gates, mixture preparation,
measurements, and resets require no $T$ gates in this accounting.
Generic $R_Z$ rotations carry the synthesis cost. We approximate them
using the Ross-Selinger algorithm~\cite{RossSelinger2016}, implemented
by \texttt{gridsynth}, and count the logical $T$ gates.
The gridsynth algorithm is run with the global phase ignored because the replaced rotations are uncontrolled. Exact Clifford rotations contribute no $T$ gates; exact $T$ and $T^\dagger$ rotations each contribute one.

We use the operator-norm rotation-synthesis criterion of gridsynth algorithm and standard error-accumulation bounds for composed quantum channels~\cite{GilchristLangfordNielsen2005}. We choose an output-observable synthesis allowance of $\epsilon_{\mathrm{syn}}=0.001$, enforced through a total rotation-error budget of $2.5\times10^{-4}$ per preparation, counting every rotation occurrence and including numerical rounding errors. Across all 78 compiled paths, the largest
reconstructed bound on the output-observable error is $7.54\times10^{-4}$, below the chosen allowance.

\begin{figure}[!htbp]
\centering
\includegraphics[width=\linewidth]{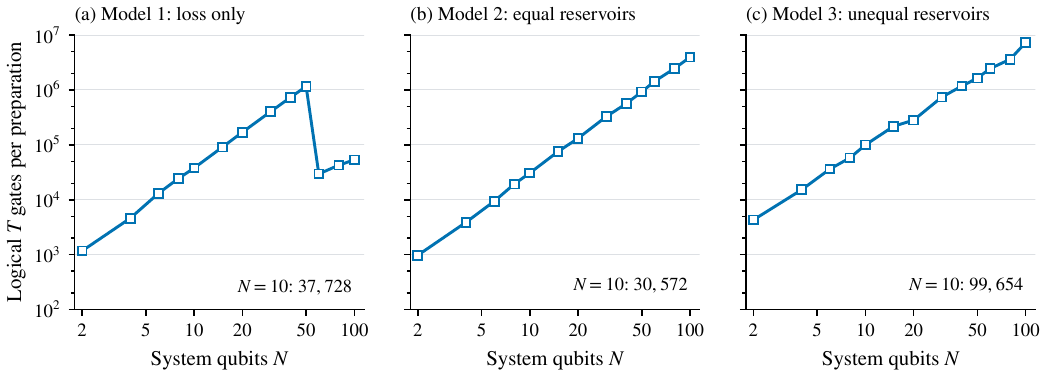}
\caption{Logical $T$-gate counts for the selected warped-family
preparations, with the common half-filled initial mixture and an output
observable synthesis allowance of 0.001. Points show means over path
seeds 29 and 30; bands span their observed range. Annotations highlight
$N=10$. Both axes are logarithmic, and lines connect the 13 computed
sizes. Counts come from actual \texttt{gridsynth} words replacing the
native $R_Z$ rotations, including exact $T/T^\dagger$ rotations, per
complete preparation and $Z$ readout. Sampling and measurement-shot
multipliers are excluded.}
\label{fig:logicalt_scaling}
\end{figure}

The resulting resource count is
\begin{equation}
 N_T=N_T^{\mathrm{exact}}
       +\sum_{\vartheta\ \mathrm{generic}}m_\vartheta\,t_\vartheta,
 \label{eq:logicalt_count}
\end{equation}
where $t_\vartheta$ is the number of $T$ gates in the synthesized word.
Repeated angles reuse that word with their full circuit multiplicity.
Figure~\ref{fig:logicalt_scaling} reports the counts for path seeds 29
and 30 at each model and size. At $N=10$, Models 1, 2, and 3 require
37\,728, 30\,572, and 99\,654 logical $T$ gates, respectively.
At $N=100$, the corresponding counts are 53\,232, 3\,959\,292, and
7\,329\,842.

The schedules were selected using the preparation-step criterion;
their logical $T$ costs were evaluated afterwards.
These are logical gate counts for constructed implementations of the
selected native factorizations. Circuit-wide $T$ optimization has not
been applied. Alternating $X/Y$ readout can use Clifford basis changes
without additional $T$ synthesis. Trajectory and shot counts multiply
the per-circuit costs; physical fault-tolerant qubit counts and runtime
additionally require a code, logical error budget, and magic-state
factory design.

\subsection{ Extension To XXZ Benchmark }
\label{sec:xxz_extension}
The exact solvability of the XX benchmarks allows circuit design and
discretization error to be assessed independently of the uncertainty in the reference solution. This provides a controlled setting for comparing
implementations of dissipative evolution, although it does not establish
a computational advantage for preparing these particular steady states.
Their tractability also makes them useful starting points for schedule
selection beyond the free-fermion setting. The relevant question is
whether a schedule selected using an inexpensive reference remains
effective after interactions are introduced, and what additional
validation that reuse requires.

One route is to optimize a schedule on a tractable neighboring model and
transfer it to the interacting system. The broader idea of learning a
protocol in an accessible setting and reusing it elsewhere has precedents: noninteracting control protocols have been tested in interacting Majorana systems~\cite{Coopmans2021ProtocolTransfer}, and classical proxy models have been used to select parameters for quantum
optimization~\cite{Sud2024ProxyParameters}. Here, the transferred
quantities are the time steps of a randomized Lindblad discretization,
and performance is judged against stationary local observables.

The XXZ extension provides a direct test of this route. We retain the
endpoint pump/loss reservoirs and consider
\begin{equation}
H_{\Delta,h}=\frac{J}{2}\sum_{j=1}^{N-1}
\left(X_jX_{j+1}+Y_jY_{j+1}+\Delta Z_jZ_{j+1}\right)
+\frac{h}{2}\sum_{j=1}^{N}(-1)^{j-1}Z_j,
\label{eq:transfer-hamiltonian}
\end{equation}
with $\Gamma=J$, $p_L=0.9$, $p_R=0.1$, and
$\rho_0=(I/2)^{\otimes N}$. The $ZZ$ interaction couples the one-body
covariance to higher-order correlations; the staggered field can
additionally break the homogeneous XXZ
integrability~\cite{MendozaArenas2015StaggeredXXZ}. At each
$N=4,6,8,10$, the first-order warped-cosine schedule selected at
$\Delta=h=0$ is reused at the same size without changing its time steps
or preparation length. Only the Hamiltonian gates are changed to implement $H_{\Delta,h}$; the splitting order and randomized boundary prescription remain fixed.

\begin{figure}[!htbp]
\centering
\includegraphics[width=\linewidth]{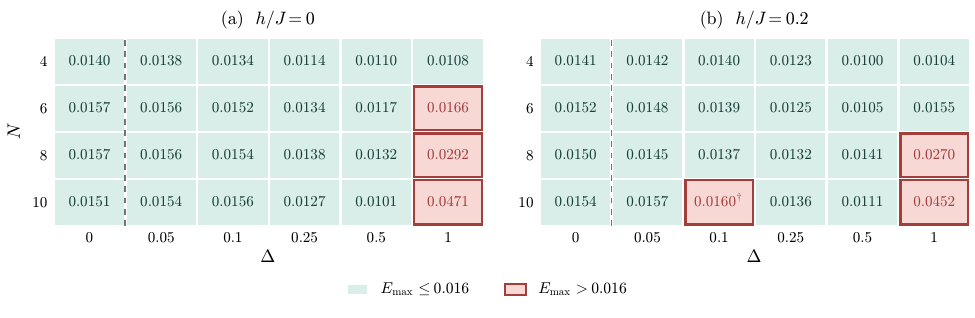}
\caption{Unchanged transfer of XX-selected warped-cosine schedules:
(a) $h=0$ and (b) $h/J=0.2$. Entries give the maximum mean-observable
error $E_{\max}$; green cells satisfy $E_{\max}\leq0.016$, and red
outlined cells fail. The dashed divider separates the $\Delta=0$
controls. The preparation lengths remain 31, 45, 54, and 72 steps at
$N=4,6,8,10$, respectively. The dagger marks the borderline value
$E_{\max}=0.01601766$, which exceeds the threshold despite rounding to
$0.0160$.}
\label{fig:xxz-transfer-map}
\end{figure}

Figure~\ref{fig:xxz-transfer-map} resolves the outcome over the full tested
grid $\Delta\in\{0,0.05,0.1,0.25,0.5,1\}$ and $h/J\in\{0,0.2\}$.
Each entry is the maximum error in site populations and bond currents
divided by $J$, relative to an independently computed continuous-Lindblad stationary state. The maximum includes the preparation output and every complete-step continuation node over at least $10/J$, using the frozen final step. The interacting calculations retain the complete charge-zero density-operator sector, without a Gaussian covariance closure.

Unchanged transfer passes in 34 of 40 interacting cases; the eight noninteracting controls pass separately. Among the tested $0<\Delta\leq0.5$ cases, 31 of 32 pass. The exceptions at
$N=10$, $\Delta=0.1$, and $h/J=0.2$ narrowly exceed the threshold
and are repaired by one additional final step. Stronger interactions
produce larger failures: at $\Delta=1$, only three of eight cases pass
unchanged. The two ten-site failures require 1575 and 1480 additional
repetitions of the final step for $h=0$ and $h/J=0.2$, respectively
(Appendix~\ref{app:transfer-repairs}). Such extensions must be counted as longer preparations rather than successful unchanged transfers. These results support using transferred schedules as candidates
whose accuracy and cost must be checked for each target.

\section{Hardware implementation and error mitigation}
\label{sec:hardware}
We execute ten-site randomized Lie--Trotter preparations for the
equal-reservoir and unequal-reservoir models on \texttt{ibm\_phoenix}.
Each circuit uses ten system qubits and two endpoint bath qubits,
starts from $\rho_0=(I/2)^{\otimes 10}$, and samples one boundary jump
per step. We first describe mitigation procedures and preparation
controls, then assess the measured populations and currents. The
preparations use 23 steps for Model~2 and 72 steps for Model~3, with
the Hamiltonian normalization, reservoir parameters, and step order
of the scaling study.

\subsection{Mitigation procedures and preparation controls}
\label{sec:hardware_mitigation} 
For each sampled jump path, we execute an unmodified circuit and
Pauli-twirled variants of the same circuit. Random single-qubit Pauli
frames surround every native CZ gate, with the compensating frames
chosen to preserve its ideal action, following the noise-tailoring
approach of Ref.~\cite{WallmanEmerson2016}. We also randomize the final
measurement with balanced $X$ masks and undo those masks in the recorded
bitstrings. Each twirled estimate averages four variants. The raw and
twirled arms use the same paths and the same total shots per path.

\begin{figure}[!tb]
\centering
\includegraphics[width=\linewidth]{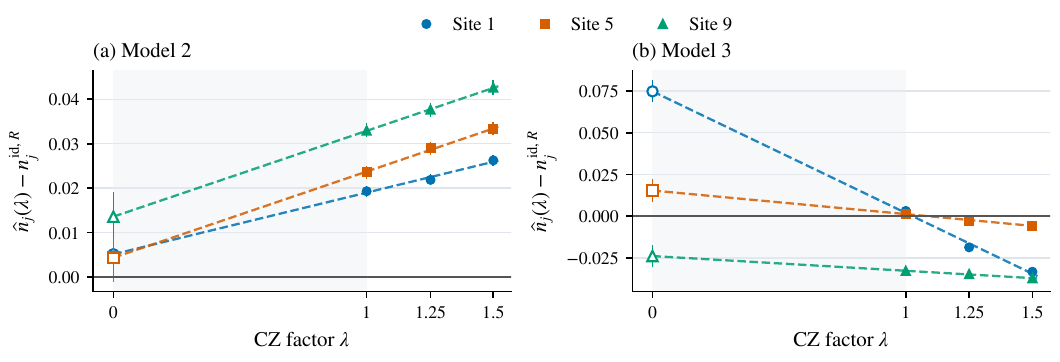}
\caption{CZ-folding diagnostics at the preset sites $j=1,5,9$.
Filled symbols show twirled population residuals from the same-path
ideal at the executed factors $1,1.25,1.5$; bars are $\pm1.96$ conditional
shot standard errors. Dashed lines are the unweighted linear fits and
open symbols their zero-noise intercepts. Shading indicates the
extrapolated region. }
\label{fig:hardware_noise_scaling}
\end{figure}

To scale the entangling-gate noise, we fold CZ gates, a local unitary-folding construction~\cite{GiurgicaTiron2020Folding}.
The resulting CZ-count factors are $\lambda=1,1.25,1.5$; the folded subsets are nested, and common gate copies retain their Pauli frames across factors. An unweighted linear fit to the three twirled estimates gives the zero-noise extrapolation (ZNE)~\cite{TemmeBravyiGambetta2017}
\begin{equation}
 \widehat n_j^{\mathrm{ZNE}}
 =\frac{17}{6}\widehat n_j(1)
  +\frac13\widehat n_j(1.25)
  -\frac{13}{6}\widehat n_j(1.5).
 \label{eq:hardware_zne}
\end{equation}
Neither the stationary target nor the ideal circuit output enters the
fit. For equal independent uncertainties at the three factors, the
standard error is amplified by $\sqrt{77/6}\simeq3.58$ relative to one
factor with the same shot count. Only the CZ count is deliberately
scaled: the longer folded circuits also experience idling, reset,
single-qubit, and measurement errors. The scale dependence in
Fig.~\ref{fig:hardware_noise_scaling} therefore provides a diagnostic of
the extrapolation, rather than a guarantee that its intercept removes
all device error.

Every mitigation job also contains all-zero, all-one, and half-filled
preparation controls in both raw and twirled form, with 2048 shots per
preparation and arm. The zero and one controls define a marginal affine
state-preparation-and-measurement (SPAM) correction,
\begin{equation}
 \widehat n_{j,\mathrm{corr}}
 =\frac{\widehat n_j-a_j}{b_j-a_j},
 \qquad
 a_j=\widehat n_j(\ket{0}^{\otimes 10}),\quad
 b_j=\widehat n_j(\ket{1}^{\otimes 10}).
 \label{eq:hardware_spam}
\end{equation}
We calibrate each job separately before averaging its results with the
other jobs, and we use the twirled calibration for all three twirled noise factors. The half-filled control is held out of the calibration and tests its transfer to a different preparation. This procedure includes preparation error as well as readout response; no clipping, target fitting, or retrospective job exclusion is applied.

For Model~3 currents, the same marginal calibration is extended to the
measured neighboring-site parities. Writing $c_j=1-a_j-b_j$ and
$d_j=b_j-a_j$, the corrected parity is
\begin{equation}
 \widehat{\langle z_jz_{j+1}\rangle}_{\mathrm{corr}}
 =\frac{\widehat{\langle z_jz_{j+1}\rangle}
 -c_j\widehat{\langle z_{j+1}\rangle}
 -c_{j+1}\widehat{\langle z_j\rangle}+c_jc_{j+1}}
 {d_jd_{j+1}},
 \label{eq:hardware_pair_spam}
\end{equation}
where $z_j\in\{-1,1\}$ is the decoded outcome after the chosen basis
rotation. This assumes a product of local affine responses; it does
not invert correlated readout errors or correct basis-rotation and
evolution errors. The half-filled control also tests the corresponding
$Z$-parity correction, whose ideal value is zero.

\subsection{Executed protocols and reference errors}
\label{sec:hardware_protocols}

The Model~2 protocol has $p_L=p_R=0.25$, $J=\Gamma$, and
$H=(J/2)\sum_j(X_jX_{j+1}+Y_jY_{j+1})$. It uses 23 equal steps
with $J\tau=1.3842$ and $JT=31.8368$, with the
Hamiltonian even- and odd-bond layers preceding the sampled jump.
The selected schedule is constant, although its family label
is \texttt{warped\_cosine}. Each twirled factor averages four variants with one
shot each. The complete run contains $65\,536$ paths in 64 jobs,
$852\,928$ circuits, and $1\,835\,008$ shots including controls. The three factors contain 460, 576, and 690 CZ gates per preparation.

For Model~3, $p_L=0.9$, $p_R=0.1$, $J=\Gamma$, and
$H=(J/2)\sum_j(X_jX_{j+1}+Y_jY_{j+1})$. The Hamiltonian layers
precede the sampled jump. We execute the 72-step warped-cosine schedule
selected in the scaling study, with
$(J\tau_{\max},J\tau_{\min},q)=(0.548046,0.0116906,0.626047)$
and $JT=14.8600$; the full-precision increments define the executed
schedule. The run uses 16\,384 paths and 16 shots per path, measurement
basis, and raw arm or twirled noise factor. Each twirled factor averages
four variants with four shots each. Across 86 jobs, the complete run
contains 640\,266 circuits and 4\,202\,496 shots, including controls.
The three factors contain 1440, 1800, and 2160 CZ gates per preparation.
Both mitigation runs measure all ten populations in the $Z$ basis;
Model~3 additionally measures all nine normalized bond currents using
the two alternating $XY$ and $YX$ settings.

For each experiment, we compute the ideal population profile
$n_j^{\mathrm{id},R}$ using exactly the $R$ executed jump paths, averaging the initial mixture and bath outcomes analytically. We report both the mean absolute error
$\mathrm{MAE}_{\mathrm{id}}=10^{-1}\sum_j|\widehat n_j-n_j^{\mathrm{id},R}|$
and the maximum error
$E_{\mathrm{id}}=\max_j|\widehat n_j-n_j^{\mathrm{id},R}|$.
Accuracy relative to the physical steady state is measured separately by
$E_*=\max_j|\widehat n_j-n_{j,*}|$. The distinction matters because the ideal output of a finite path ensemble can already differ from the target. In particular, agreement with $n^{\mathrm{id},R}$ alone does not establish the full observable accuracy criterion used in the scaling study. For Model~3 currents, we analogously report the mean absolute and
maximum errors of $\widehat I_j/J$ against the same-path ideal, and
$E_{*,I}=\max_j|\widehat I_j-I_{j,*}|/J$ against the stationary target.

\begin{figure}[!tb]
\centering
\includegraphics[width=\linewidth]{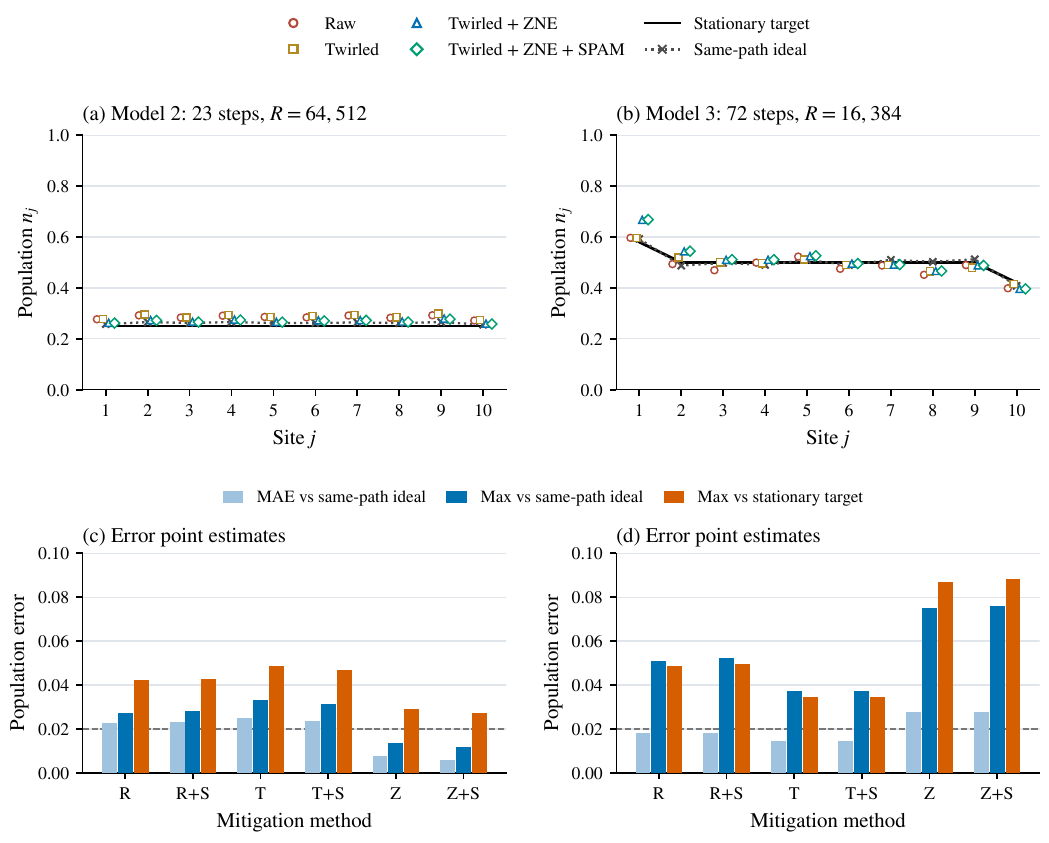}
\caption{Population mitigation on \texttt{ibm\_phoenix} for the ten-site
Model~2 and Model~3 protocols. (a,b) Measured populations with pointwise
95\% bootstrap intervals, the ideal mean for the executed jump paths,
and the physical stationary target. Both population panels span the
full range $0\le n_j\le1$. (c,d) Mean absolute and maximum
errors against the same-path ideal, and maximum errors against the
stationary target. R, T, Z, and S denote raw, twirled, twirled with ZNE,
and SPAM correction, respectively. The dashed line marks 0.02 for the
population error.}
\label{fig:hardware_mitigation}
\end{figure}

Population intervals in Fig.~\ref{fig:hardware_mitigation}, current
intervals in Fig.~\ref{fig:hardware_model3_currents}, and the folding
diagnostics in Fig.~\ref{fig:hardware_noise_scaling} use 2000 paired
bootstrap resamples of complete paths within each collected job, with
joint control-count resampling for SPAM correction. Error comparisons
resample the matched ideal paths with the same indices. The one-shot
Model~2 twirl variants are retained within their path records;
evolution shots are not resampled a second time. These are pointwise,
descriptive intervals conditional on the observed jobs and twirl
variants; they omit calibration-model bias and drift. Aggregate errors
are plotted as point estimates.

\subsection{Equal-reservoir results: Model 2}
\label{sec:hardware_model2}

The physical target has $n_{j,*}=0.25$ at every site. The exact mean
of the 23-step digital preparation has maximum population error
$0.01558$. For the $65\,536$ measured paths, the ideal mean has
$E_*=0.01583$ before device noise. Comparing the measured output
with this same-path ideal separates the additional hardware
discrepancy from the finite-step preparation and path-sampling errors.

The raw hardware profile has $\mathrm{MAE}_{\mathrm{id}}=0.02281$,
$E_{\mathrm{id}}=0.02696$, and $E_*=0.04243$
[Fig.~\ref{fig:hardware_mitigation}(a,c)]. Twirling alone increases
the same-path MAE to 0.02507. ZNE reduces it to 0.00769, with
$E_{\mathrm{id}}=0.01306$. Adding job-local SPAM correction gives
$\mathrm{MAE}_{\mathrm{id}}=0.00609$ and $E_{\mathrm{id}}=0.01119$,
a 73.3\% reduction in MAE from the raw result. The paired-bootstrap
MAE change is $-0.01672$, with a 95\% interval
$[-0.01804,-0.01526]$ under the stated resampling assumptions.

The improvement is already present without SPAM inversion, which
matters because the held-out mixture controls reveal limitations
of the affine model. The largest corrected-control discrepancy
occurs at site~7 in one twirled job: the inferred population is
0.37343 instead of 0.5. All four terminal-twirled variants at this
site are biased low, while the raw half-filled control gives
0.50830. The minimum zero/one calibration contrast across the
collected jobs is 0.95508, so this discrepancy is not an
ill-conditioned inversion. All collected jobs are retained.

Relative to the stationary target, the maximum population error
is 0.04243 raw, 0.04848 twirled, 0.02870 with ZNE, and 0.02683
with ZNE plus SPAM, the last occurring at site~9. The measured
profiles therefore show reduced circuit error while remaining
above the population-target tolerance of 0.02. The largest
pointwise 95\% interval half-width after ZNE plus SPAM is 0.00582;
the unmitigated $S=4$ sampling budget does not establish the same
precision after extrapolation.

\subsection{Unequal-reservoir results: Model 3}
\label{sec:hardware_model3}

The stationary target has populations
$(0.58,0.5,\ldots,0.5,0.42)$ and uniform normalized current
$I_{j,*}/J=0.32$. For the executed 72-step schedule, the exact mean
circuit has a maximum population-and-current error of 0.01515 at the
preparation output. The ideal mean of the 16\,384 executed paths
differs from this exact mean by at most 0.00136 across the 19
observables; its maximum stationary discrepancy is 0.01651. Thus the
implemented schedule and path ensemble provide a reference consistent
with the scaling study before device errors are included.

Against the same-path ideal, the raw population profile has
$\mathrm{MAE}_{\mathrm{id}}=0.01814$ and $E_{\mathrm{id}}=0.05113$.
Twirling reduces these to 0.01432 and 0.03707
[Fig.~\ref{fig:hardware_mitigation}(b,d)]. The paired-bootstrap change
in population MAE is $-0.00383$, with a 95\% interval
$[-0.00466,-0.00292]$. ZNE instead increases the population MAE to
0.02753 and the maximum error to 0.07487. Its MAE change relative to
twirling is $+0.01322$, with a 95\% interval $[0.01138,0.01511]$.
SPAM correction changes these ZNE errors only slightly, to 0.02787
and 0.07598. Relative to the physical target, the maximum population
error is 0.04860 raw, 0.03455 twirled, and 0.08825 with ZNE plus SPAM.
The largest corrected held-out mixture discrepancy is 0.13361 from
half filling in one raw job; all jobs are retained.

\begin{figure}[!tb]
\centering
\includegraphics[width=\linewidth]{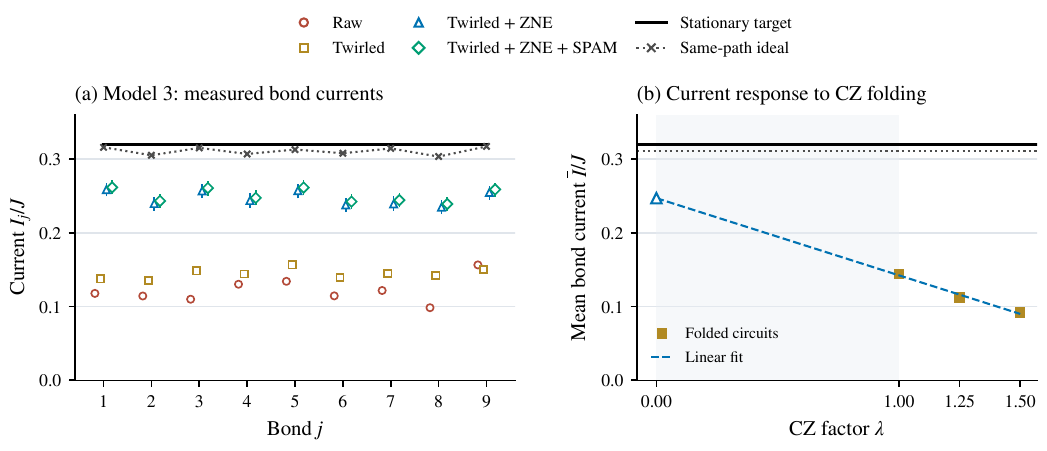}
\caption{Current measurements for the 72-step Model~3 preparation on
\texttt{ibm\_phoenix}. (a) Bond currents with pointwise 95\% paired-bootstrap
intervals, the same-path ideal, and the physical stationary target.
(b) Mean bond current at the three CZ-folding factors, its predeclared
linear fit, and the zero-noise intercept. Bars show 95\% paired-bootstrap
intervals, and shading marks the extrapolated region. The curved
response over the measured factors limits interpretation of the linear
intercept as an unbiased estimate.}
\label{fig:hardware_model3_currents}
\end{figure}

The currents show a different response to mitigation
[Fig.~\ref{fig:hardware_model3_currents}(a)]. The mean normalized bond
current increases from 0.12202 raw to 0.14436 with twirling, 0.24712
with ZNE, and 0.25106 with ZNE plus SPAM, compared with the stationary
value 0.32. The same-path current MAE decreases from 0.18910 raw to
0.06006 with ZNE plus SPAM, a reduction of 68.2\%. The paired-bootstrap
change is $-0.12904$, with a 95\% interval $[-0.13259,-0.12562]$.
The corrected mean current has a 95\% interval $[0.24774,0.25447]$,
and its maximum stationary current error remains $E_{*,I}=0.08084$.

The measured mean currents at factors $1,1.25,1.5$ are 0.14436,
0.11229, and 0.09200, respectively, as shown in Fig.~\ref{fig:hardware_model3_currents}(b). Their second difference
is 0.01179, with a paired-bootstrap 95\% interval $[0.00957,0.01396]$,
showing curvature over the sampled factors. The linear extrapolation
therefore improves the current estimate without establishing an
unbiased noise model. Taken together, the populations and currents
show that the optimized circuit resolves transport and that mitigation
can improve one observable family while worsening another. For
comparison, uniform half filling has population MAE 0.016 and maximum
population error 0.08, while the fully relaxed bath-only profile
$(0.9,0.5,\ldots,0.5,0.1)$ has maximum population error 0.32.
Both analytic references carry zero current and are not executed
controls. The measured currents distinguish transport from these
references, but the run does not meet the full stationary-observable
accuracy criterion.

\section{Discussion}
\label{sec:discussion}
Preparing stationary observables permits a broader design space than
reproducing a prescribed transient. The intermediate dynamics serve
to approach the target, allowing circuit construction and time-step
selection to be guided by their combined effect on relaxation and
stationary bias. The usefulness of an individual step therefore
depends on its role within the complete preparation sequence.

The benchmarks show that circuit construction and time-step selection
provide complementary ways to reduce the resources needed to prepare
stationary observables. Randomized dissipation lowers per-step
overhead, while nonuniform schedules balance initial relaxation
against finite-step stationary bias.

Future work should develop schedule-selection and validation procedures
for systems without efficiently computable stationary references,
using transfer from tractable models or prescribed coarse-to-fine
schedules. Step-size extrapolation could further reduce discretization
bias~\cite{MohammadipourLi2025}, provided nonuniform schedules are refined
consistently at matched physical times. Reliable validation must also
account for incomplete relaxation and sampling uncertainty.

Hardware studies should evaluate mitigation jointly for populations
and currents, since improvements need not carry across observable
families. Resource comparisons should include classical schedule
selection, validation circuits, randomized paths, and measurement shots
alongside preparation depth. Extending the interacting benchmarks to
larger systems also requires quantitative control of the implemented
channel's finite-step mixing and stationary defect.

For fault-tolerant implementations, circuit-wide optimization,
randomized synthesis~\cite{Campbell2017MixingSynthesis}, and
error-corrected Clifford operations with injected analog
rotations~\cite{Akahoshi2024STAR,Toshio2025PracticalSTAR}
could reduce logical $T$ costs. Small error-detecting codes offer
complementary protection, although universal rotations may remain
unprotected~\cite{Self2024Iceberg,Froland2026IBMDetection}.
Their evaluation must account for syndrome extraction, rejected shots,
and path-dependent acceptance. Using detected faults to replace
intended resets could avoid postselection~\cite{Chertkov2026AdaptiveDetection},
provided the endpoint pump/loss channels are preserved. 

\section{Conclusions}

We have benchmarked quantum circuits for preparing stationary populations
and currents in boundary-dissipative XX chains, examining how circuit
construction and time-step selection affect preparation cost.
Reset-aware simplification and measurement-based feed-forward reduce
the control overhead of shared-label dilations, while rate-weighted
randomization gives an endpoint-local first-order circuit with $N+2$
qubits, one bath interaction, and one reset per step. For the ten-site
loss-only benchmark, the coherent, conditional, and randomized
implementations require 81, 22, and 20 CZ gates per step, respectively.

Exact covariance propagation allows the benefit of time-step selection
to be assessed against a common observable-error criterion. For the
unequal-reservoir chain, the selected warped-cosine schedules reduce
the preparation from 371 to 72 steps at ten sites and from 2939 to
422 steps at 100 sites, relative to the best constant steps found in
our searches. The latter reduction is $85.6\%$, with both preparations
satisfying the mean-error tolerance of $0.016$ throughout the checked
continuation window. For the target-preserving models, choosing a
suitable large constant step accounts for most of the savings.
This contrast identifies the balance between finite-step relaxation
and stationary bias as a central consideration in schedule design.

The interacting XXZ tests extend this assessment beyond covariance
closure. Reusing the XX-selected schedules without retuning passes
the acceptance criterion in 34 of 40 interacting cases at sizes up to
ten spins, with failures concentrated at stronger interactions.
These results support using tractable neighboring models to generate
candidate schedules, followed by validation for the target model and
initial state. The exactly solvable benchmarks provide controlled tests
of dissipative implementations; direct product-state or Gaussian
preparation remains cheaper when these particular stationary targets
are already known.

The resource analysis distinguishes per-preparation gate savings from
logical rotation-synthesis costs and the statistical workload of
estimating observables. Ten-site experiments on \texttt{ibm\_phoenix}
connect these estimates to measured populations and currents.
For equal reservoirs, ZNE with SPAM correction reduces the mean
absolute population error against the matched ideal circuits from
$0.0228$ to $0.0061$. For unequal reservoirs, the hardware executes
the selected 72-step warped-cosine schedule and measures both observable
families. ZNE with SPAM correction reduces the same-path current MAE
from $0.1891$ to $0.0601$, but increases the population MAE from
$0.0181$ to $0.0279$. The remaining maximum population and normalized
current errors against the stationary target are $0.0882$ and $0.0808$
under this correction. Further work should assess mitigation jointly across
populations and currents and compare schedule selection, sampling,
and error protection through their combined cost at fixed observable
accuracy.

\begin{acknowledgments}
This work was supported by NSF Grant DMS-2411120 and the National Energy Research Scientific Computing Center (NERSC) under Contract No.~DE-AC02-05CH11231 and award DDR-ERCAP0035683.
\end{acknowledgments}
\appendix
\section{Stationary covariance and direct Gaussian synthesis}
\label{app:target}
Let $E_{jk}=\ket j\bra k$, $\bar p=(p_L+p_R)/2$, $c=I_*/(2J)$, and $h=\Gamma I_*/(4J^2)$. The ansatz
\begin{equation}
 C_*=\bar p\id_N+h(\Pi_1-\Pi_N)
 +ic\sum_{j=1}^{N-1}(E_{j,j+1}-E_{j+1,j})
 \label{eq:targetansatz}
\end{equation}
solves the stationary Lyapunov equation. Its endpoint diagonal equations are
$\Gamma(p_L-C_{*,11})=I_*=\Gamma(C_{*,NN}-p_R)$, and its endpoint-neighbor equations give $Jh=\Gamma c/2$. The interior equations cancel because both the bulk diagonal and nearest-neighbor coefficients are constant. These relations give Eq.~\eqref{eq:ness} and the stated boundary populations. The exact XX solution of Ref.~\cite{yamanaka2023} also treats independently specified reservoir occupations.

Stability of $A$ follows from
$2\operatorname{Re}\lambda\norm{v}_2^2=-v^\dagger Gv$ for $Av=\lambda v$. A zero real part forces both endpoint components to vanish; the nearest-neighbor recurrence then forces $v=0$. Hence the covariance solution is unique. Its integral representation, and the analogous representation of $\id-C_*$ with source $G-P$, show $0\le C_*\le\id$.

For the density-matrix claim, write global parity as $\mathcal P=\prod_jZ_j$. At the right endpoint, $\sigma_N^-=\mathcal P f_N$ and $\sigma_N^+=-\mathcal P f_N^\dagger$. On parity-even density operators, these jumps give the same dissipators as $f_N$ and $f_N^\dagger$. The spin dynamics therefore agrees in this sector with a quadratic, $U(1)$-covariant fermionic Lindbladian. Its Gaussian state with covariance $C_*$ is stationary. Diagonalizing $C_*$ and decomposing its mode transformation into at most $N(N-1)/2$ adjacent Givens rotations gives the direct baseline in Sec.~\ref{sec:models}. The full ten-spin calculation independently verifies stationarity of this reconstructed density operator.

\section{Kraus representation of the conditional shared-label circuit}
\label{app:kraus}
For each jump define operator functions
\begin{equation}
 A_\alpha=\cos\sqrt{\tau V_\alpha^\dagger V_\alpha},\qquad
 B_\alpha=-i\sqrt\tau V_\alpha\operatorname{sinc}
 \sqrt{\tau V_\alpha^\dagger V_\alpha},
\end{equation}
where $\operatorname{sinc}(0)=1$. Starting from bath label zero, the ordered
shared-label channel has Kraus operators
\begin{equation}
 K_0=A_m\cdots A_1U_H,\qquad
 K_\alpha=B_\alpha A_{\alpha-1}\cdots A_1U_H.
\end{equation}
Each $A_\alpha$ is the reference-label outcome and $B_\alpha$ is the occupied-label
outcome of that jump interaction. Once label $\alpha$ is occupied, later factors
coupling zero to a distinct label act as the identity on that sector. Measuring
and retaining this classical branch, then skipping the remaining factors, produces
exactly these Kraus operators. This gives an explicit proof of the equivalence
used in Sec.~\ref{sec:circuits}.

\section{Exact finite-step covariance maps}
\label{app:maps}
The mean channel can be evaluated without sampling.
Let $U_{\mathrm{sp}}(\tau)$ be the single-particle representation
of the ordered system unitary $U_H(\tau)$.
For $b\in\{L,R\}$, define
\begin{equation}
 \Pi_b\equiv\Pi_{s_b},\qquad s_L=1,\quad s_R=N.
\end{equation}
Set
\begin{equation}
 a(\tau)=\cos\sqrt{2\Gamma\tau},\qquad
 s(\tau)=1-a(\tau)^2,\qquad
 T_b(\tau)=\id_N+[a(\tau)-1]\Pi_b.
\end{equation}
After
$\widetilde C=U_{\mathrm{sp}}(\tau)C
U_{\mathrm{sp}}^\dagger(\tau)$,
the exact conditional covariance maps are
\begin{equation}
 F_{b,-,\tau}(C)=T_b(\tau)\widetilde C T_b(\tau),\qquad
 F_{b,+,\tau}(C)=T_b(\tau)\widetilde C T_b(\tau)+s(\tau)\Pi_b.
 \label{eq:branch}
\end{equation}
Averaging Eq.~\eqref{eq:branch} with Eq.~\eqref{eq:weights} gives
\begin{equation}
 \overline F_\tau(C)
 =\frac12\sum_{b=L,R}
 T_b(\tau)U_{\mathrm{sp}}(\tau)C
 U_{\mathrm{sp}}^\dagger(\tau)T_b(\tau)
 +\frac{s(\tau)}2(p_L\Pi_1+p_R\Pi_N).
 \label{eq:meanmap}
\end{equation}
This expression remains valid for large rotation angles.
Expanding $a(\tau)=1-\Gamma\tau+O(\tau^2)$ and
$s(\tau)=2\Gamma\tau+O(\tau^2)$ recovers Eq.~\eqref{eq:cov}.
For equal reservoirs, $C=p\id_N$ is fixed by
Eq.~\eqref{eq:meanmap} for every $\tau$.
The corresponding product density matrix is also fixed by the
rate-weighted mean channel because the Hamiltonian layers preserve
total excitation number and the averaged local pump/loss channel
fixes its one-site marginal.

\section{Scope of stationary-observable certification}
\label{app:scope}
The observables in Eq.~\eqref{eq:distance} do not determine the covariance matrix, and even the full covariance matrix does not determine a general density operator. For example,
\begin{equation}
 \rho_{\rm corr}=\tfrac34\proj{0^{\otimes N}}+\tfrac14\proj{1^{\otimes N}}
\end{equation}
has the same $C=\id_N/4$, populations, and zero currents as the Model 2 product equilibrium. Nevertheless,
\begin{equation}
 \tfrac12\norm{\rho_{\rm corr}-\rho_*}_1
 =1-(3/4)^N-(1/4)^N,
\end{equation}
which is approximately $0.943686$ for $N=10$. Convex averaging of Gaussian branches need not preserve Gaussianity, so a covariance reconstruction cannot supply a missing full-state guarantee. The preparation criterion and reported gains in this work concern stationary populations and currents.

\section{Preparation of the initial mixed state}
\label{app:initial-state}

\begin{figure}[!htbp]
\centering
\includegraphics[width=0.68\linewidth]{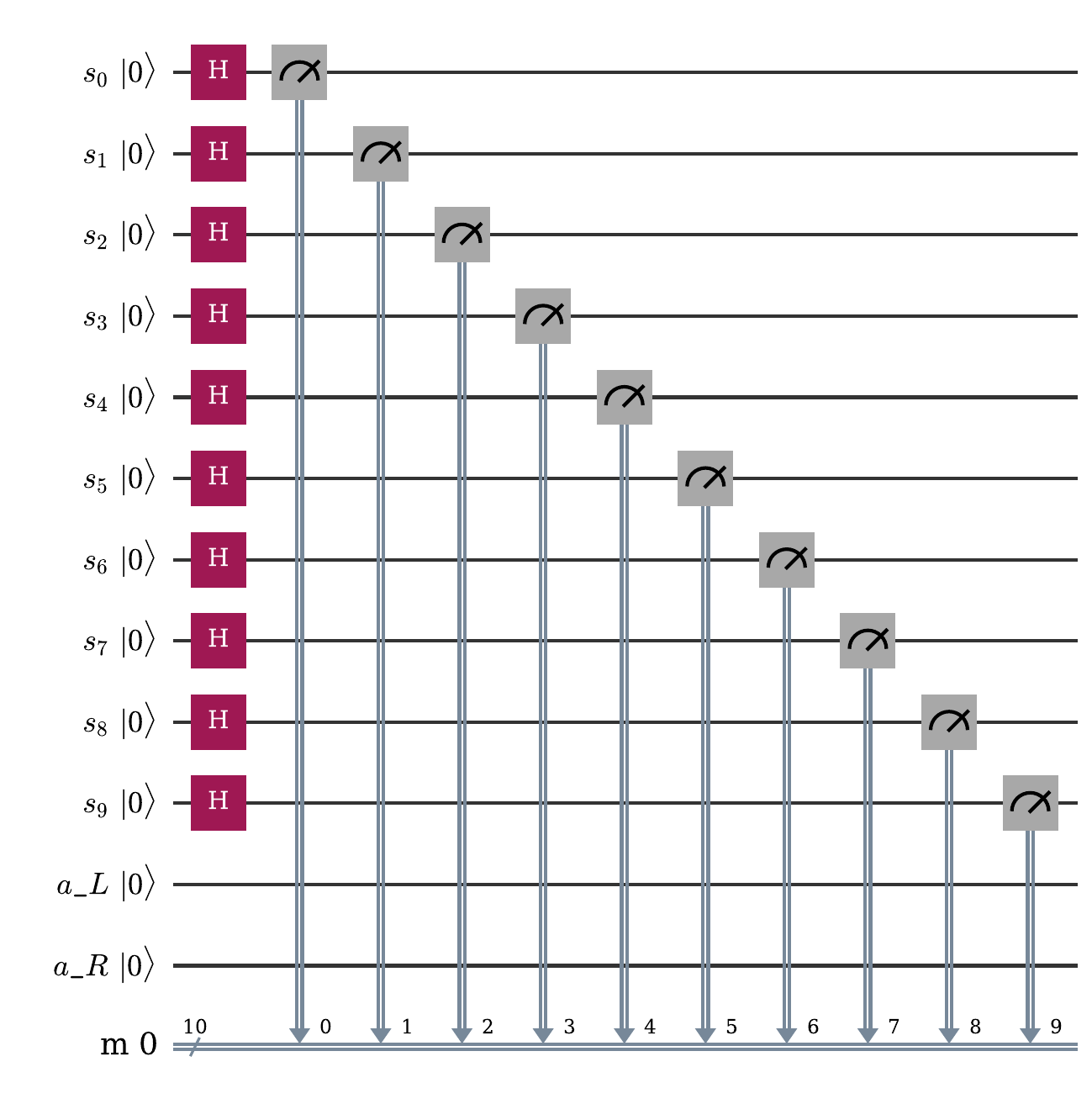}
\caption{Circuit for preparing the initial mixture at $N=10$.
The system register $s$ contains ten qubits; $a_L$ and $a_R$ are the
endpoint baths. All qubits start in $\ket{0}$. Each system qubit undergoes
$H$ followed by a $Z$ measurement, with its outcome written to the classical
register $m$. These records are ignored by the subsequent evolution,
with no postselection or system reset. Averaging over $m$ gives
$\rho_0=(I/2)^{\otimes 10}$, while the bath state remains $\ket{00}$.
The same construction applies to arbitrary $N$.}
\label{fig:initial-state-preparation}
\end{figure}

All three benchmarks use the half-filled product mixture
$\rho_0=(I/2)^{\otimes N}$. Figure~\ref{fig:initial-state-preparation}
shows its preparation from system qubits initialized in
$\ket{0}^{\otimes N}$. A Hadamard gate is applied to each system qubit,
followed by a computational-basis measurement. The measurement records
are ignored by the subsequent evolution, and no outcome is
postselected. For a single qubit, the resulting nonselective map gives
\begin{equation}
 \sum_{m=0}^{1} P_m H\ket{0}\bra{0}H^\dagger P_m
 =\frac12\ket{0}\bra{0}+\frac12\ket{1}\bra{1}
 =\frac I2,
 \qquad P_m=\ket{m}\bra{m}.
 \label{eq:initial-state-single-qubit}
\end{equation}
The independent measurements therefore prepare
\begin{equation}
 \rho_0=\frac{1}{2^N}
 \sum_{\boldsymbol m\in\{0,1\}^N}
 \ket{\boldsymbol m}\bra{\boldsymbol m}
 =\left(\frac I2\right)^{\otimes N}.
 \label{eq:initial-state-mixture}
\end{equation}
Each shot continues from its sampled computational-basis state
$\ket{\boldsymbol m}$. The system qubits are not reset after these
measurements.

\section{Physical layouts and one-step reservoir-model resources}
\label{app:one-step-compilation}

\begin{figure}[!htbp]
\centering
\begin{minipage}{0.36\linewidth}
\centering
{\small (a) Twelve-qubit placement\par}
\includegraphics[width=\linewidth]{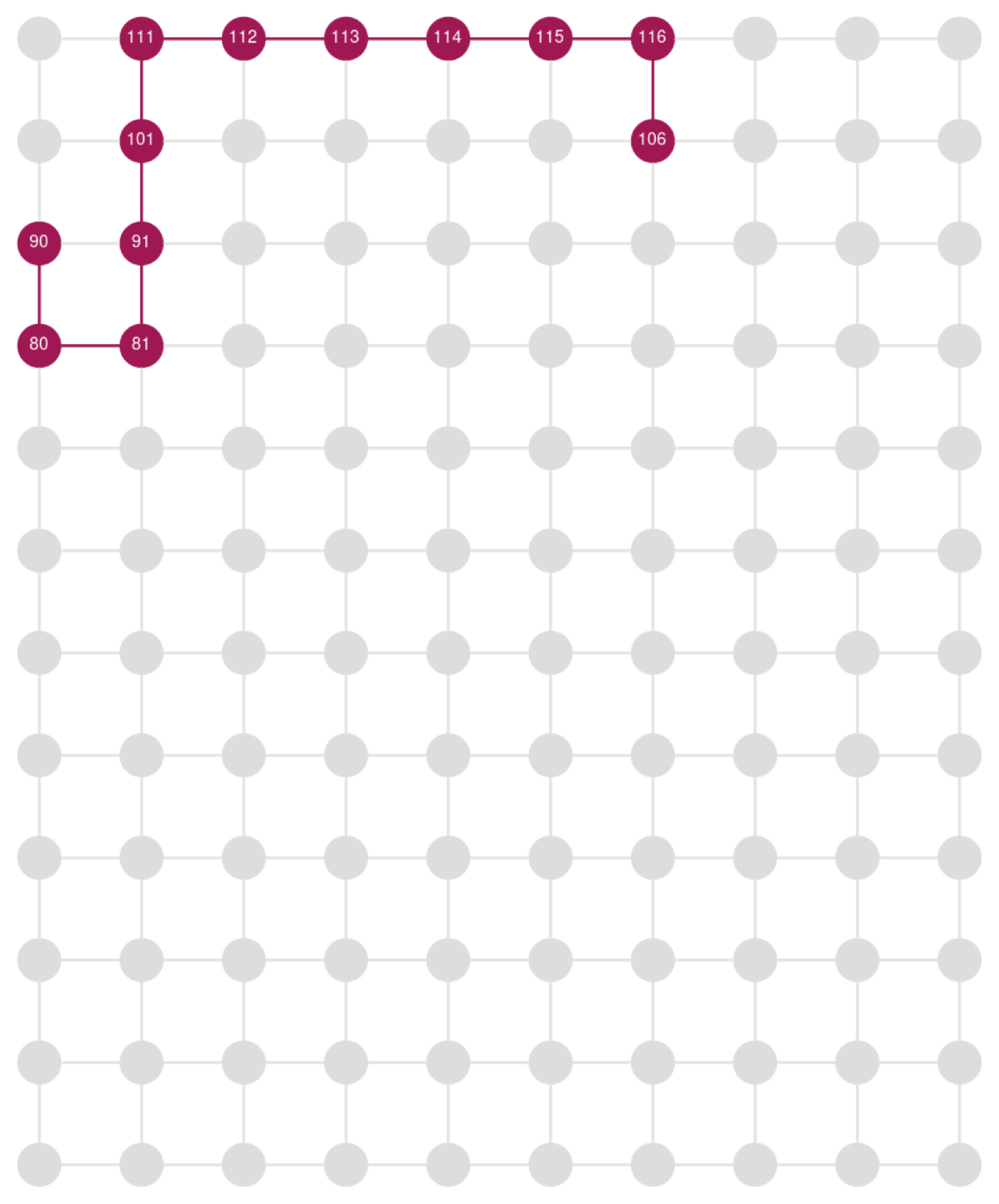}
\end{minipage}\hspace{0.06\linewidth}
\begin{minipage}{0.36\linewidth}
\centering
{\small (b) Thirteen-qubit placement\par}
\includegraphics[width=\linewidth]{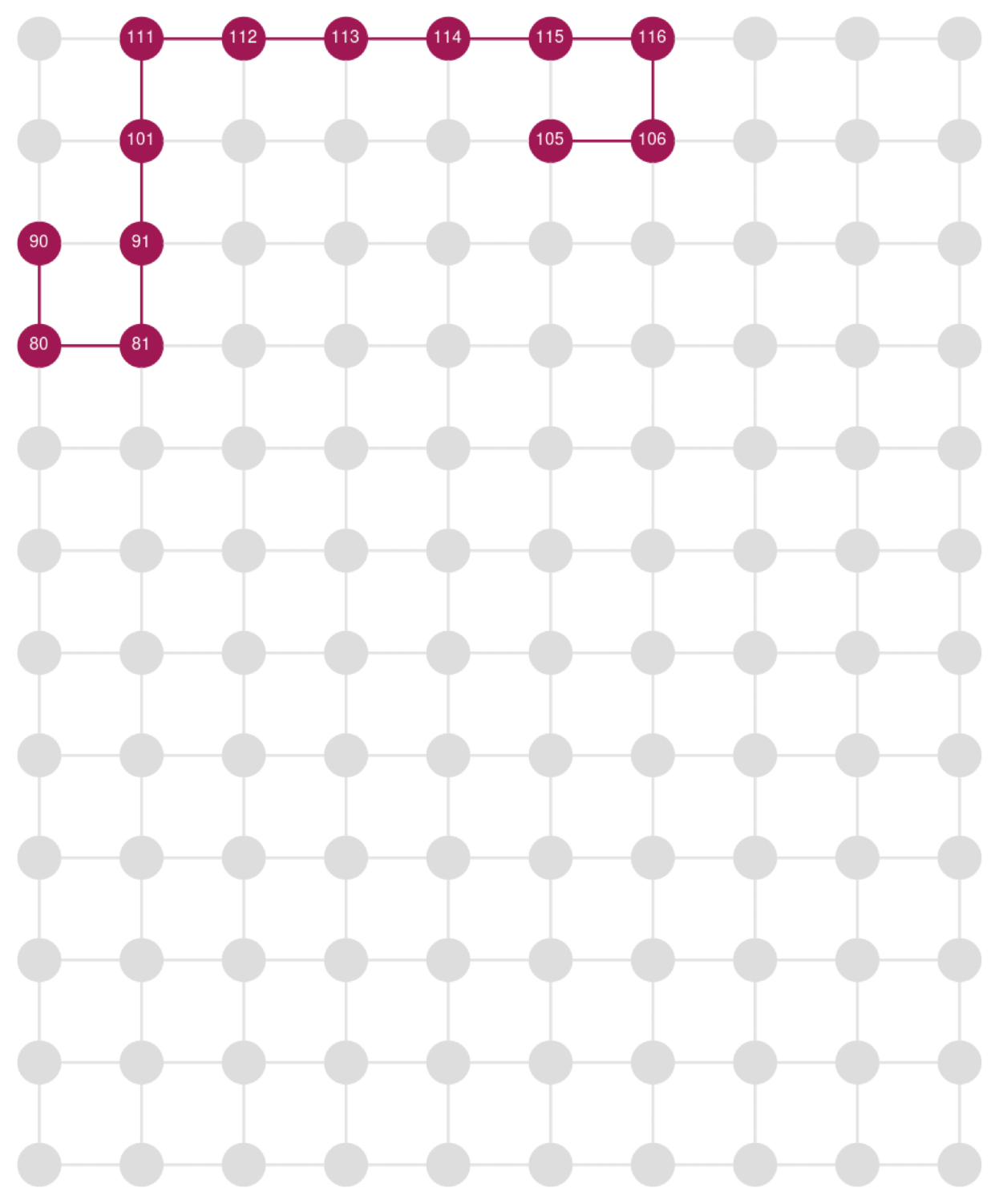}
\end{minipage}
\caption{Full 120-qubit Phoenix coupling graph. Each panel retains all 120 physical
qubits. Magenta nodes and edges show the selected placement and allowed
CZ line; unused qubits and other couplings are gray. Numbers label the
selected physical qubits. Panel (a) applies
to all Model 1 implementations and the dynamic and randomized Model 2/3
implementations. Panel (b) adds the third bath-label qubit needed by the
coherent Model 2/3 circuits. Both panels show initial placement; the
coherent final mappings are listed separately.}
\label{fig:one-step-phoenix-layout}
\end{figure}

Figure~\ref{fig:one-step-phoenix-layout} shows the initial placements.
The twelve-qubit line is
\begin{equation}
 (106,116,115,114,113,112,111,101,91,81,80,90),
\end{equation}
ordered as $(a_0,s_1,\ldots,s_{10},a_1)$.
The coherent Model 2/3 implementation adds $a_2$ at physical qubit 105
and allows the additional edge $(105,106)$. All twelve other initial
placements are retained. Table~\ref{tab:one-step-mappings} also records
the final permutations introduced by coherent routing; no gates to undo
these permutations are added. For the dynamic and randomized circuits,
$a_0$ and $a_1$ are the left and right endpoint baths.

\begin{table}[!htbp]
\centering\small
\setlength{\tabcolsep}{8pt}
\caption{Logical-to-physical mappings. The initial placement is shared by all implementations for the first twelve wires; $a_2$ is used only by the coherent Model 2/3 circuits. Dynamic and randomized circuits retain their initial placement. Coherent final permutations are retained in the resource counts.}
\label{tab:one-step-mappings}
\begin{tabular}{lrrr}\toprule
Logical wire & Initial & Model 1 final & Models 2/3 final\\\midrule
$s_{1}$ & 116 & 106 & 105\\
$s_{2}$ & 115 & 116 & 106\\
$s_{3}$ & 114 & 115 & 112\\
$s_{4}$ & 113 & 114 & 111\\
$s_{5}$ & 112 & 113 & 101\\
$s_{6}$ & 111 & 112 & 91\\
$s_{7}$ & 101 & 111 & 81\\
$s_{8}$ & 91 & 101 & 80\\
$s_{9}$ & 81 & 90 & 90\\
$s_{10}$ & 80 & 91 & 113\\
$a_{0}$ & 106 & 81 & 115\\
$a_{1}$ & 90 & 80 & 114\\
$a_{2}$ & 105 & --- & 116\\
\bottomrule
\end{tabular}
\end{table}

\FloatBarrier

For Model 2, $(p_L,p_R)=(0.25,0.25)$; for Model 3,
$(p_L,p_R)=(0.9,0.1)$. Both have four nonzero jump channels, processed
in the order $L+,L-,R+,R-$. The coherent construction uses five active
bath labels, encoded as $000,001,010,011,100$ in the bit order
$a_2a_1a_0$. Redundant controls on bath bits that are still known to be
zero are removed. The $000\leftrightarrow011$ transition is realized
by CNOT conjugation around a controlled exchange; the other active
transitions use exchanges with the corresponding open controls.
The reported counts refer to this specified binary encoding and
compilation.

The dynamic construction reuses the two endpoint bath wires and tests
whether a jump has occurred after each of the first three factors.
Later factors execute only if all preceding outcomes are zero. The
longest branch therefore contains four bath interactions, three
intermediate measurements, and two final bath resets. 

\begin{table}[!htbp]
\centering\small
\caption{One-step Model 2 resources on the \texttt{ibm\_phoenix} target. The coherent circuit uses 13 qubits, while the dynamic and randomized circuits use 12. Dynamic counts refer to the longest executed branch. All four randomized branches have identical compiled operation counts.}
\label{tab:compile-model2}
\begin{tabular}{lrrrrr}\toprule
Implementation & CZ & SX & RZ & X & Resets / measurements\\\midrule
Coherent, redundant controls removed & 289 & 642 & 430 & 29 & 3 / 0\\
Conditional dynamic & 26 & 104 & 112 & 0 & 2 / 3\\
Randomized branch (any label) & 20 & 80 & 85 & 0 & 1 / 0\\
\bottomrule
\end{tabular}
\end{table}

\begin{table}[!htbp]
\centering\small
\caption{One-step Model 3 resources on the \texttt{ibm\_phoenix} target. The coherent circuit uses 13 qubits, while the dynamic and randomized circuits use 12. Dynamic counts refer to the longest executed branch. All four randomized branches have identical compiled operation counts.}
\label{tab:compile-model3}
\begin{tabular}{lrrrrr}\toprule
Implementation & CZ & SX & RZ & X & Resets / measurements\\\midrule
Coherent, redundant controls removed & 289 & 642 & 423 & 26 & 3 / 0\\
Conditional dynamic & 26 & 104 & 112 & 0 & 2 / 3\\
Randomized branch (any label) & 20 & 80 & 85 & 0 & 1 / 0\\
\bottomrule
\end{tabular}
\end{table}

The randomized construction samples labels with probabilities
$(p_L,1-p_L,p_R,1-p_R)/2$ and uses the common compensated exchange angle
$2\sqrt{2\Gamma\tau}$. Pump branches are implemented by endpoint
$X$ conjugation. All four branches have the same native operation counts
after compilation in this comparison, although their angles and
branch probabilities need not match those of the coherent construction.
The randomized circuit reproduces the intended generator to first order;
its finite-step mean channel and trajectory-sampling cost are assessed
separately from the coherent/dynamic channel comparison.

\section{Final-step extensions of transferred schedules}
\label{app:transfer-repairs}
The extensions in Table~\ref{tab:xxz-transfer-repairs} retain the
transferred schedule and append repetitions of its final step.
The resulting preparations meet the same observable criterion, but
their added steps are excluded from the unchanged-transfer success count.
No claim of globally optimal repair is made.

\begin{table}[!htbp]
\centering
\setlength{\tabcolsep}{8pt}
\renewcommand{\arraystretch}{1.1}
\caption{Final-step extensions for the six failed unchanged transfers in Fig.~\ref{fig:xxz-transfer-map}. $M_{\mathrm{add}}$ is the first passing extension obtained by repeating the original final step; $M_{\mathrm{total}}=M_{\mathrm{XX}}+M_{\mathrm{add}}$. The same $0.016$ error and $10/J$ continuation test is used.}
\label{tab:xxz-transfer-repairs}
\begin{tabular}{rrrrrr}
\hline\hline
$N$ & $\Delta$ & $h/J$ & $M_{\mathrm{XX}}$ & $M_{\mathrm{add}}$ & $M_{\mathrm{total}}$ \\
\hline
6 & 1 & 0 & 45 & 2 & 47 \\
8 & 1 & 0 & 54 & 180 & 234 \\
8 & 1 & 0.2 & 54 & 142 & 196 \\
10 & 0.1 & 0.2 & 72 & 1 & 73 \\
10 & 1 & 0 & 72 & 1575 & 1647 \\
10 & 1 & 0.2 & 72 & 1480 & 1552 \\
\hline\hline
\end{tabular}
\end{table}

\section{Reproducibility information}
\label{app:repro}
\looseness=-1
\subsection{Offline schedule search}

For the scaling study, the configured search ranges are
\begin{equation}
 0.001\le J\tau_{\min}\le J\tau_{\max}\le2,
 \qquad JT < 10^7,
 \qquad 0.1\le q\le8,
 \qquad 1\le M\le4096.
\end{equation}
The $M=1$ case is evaluated as a single step of size $\tau_{\min}$.
The fixed-step baseline uses $J\tau=0.05$, with a separate cap of
262144 preparation steps.

We first probe constant steps using 12 logarithmically spaced values
in $[0.001,2]$ and 20 linearly spaced values in $[0.05,2]$.
Passing candidates provide an incumbent schedule and an upper
bound on the preparation length explored subsequently.

We then apply differential evolution first to constant schedules
and subsequently to the warped-cosine family. The search variables
are the integer $M$ and the logarithms of the positive continuous
parameters. Each search uses seeds 1729 and 1730, at most 24
generations per seed, and populations of 12 candidates for constant
schedules and 24 for warped schedules. Including the initial
population, these limits allow at most 300 and 600 objective
evaluations per seed, respectively. The best existing schedule is
inserted into each initial population, and no subsequent local
refinement is performed.

Candidate selection uses the threshold $0.01592$ at the output and
every final-step continuation node covering at least $10/J$.
The shortest passing candidate encountered is retained.
Optimizer convergence is recorded separately from physical
acceptance; reaching the iteration limit does not invalidate a
schedule that passes independent covariance verification.
For ten-site Model~3, both warped-schedule searches reached the
iteration limit without satisfying the optimizer's convergence
criterion.

\subsection{Hardware records}
The Model~3 hardware run was executed on \texttt{ibm\_phoenix}
between 14 and 21 November 2026 (UTC). Its 86 successful jobs cover
all 16\,384 paths and contain 640\,266 circuits and 4\,202\,496 shots,
including preparation controls. The Model~2 run was executed on \texttt{ibm\_phoenix}
between 22 November and 13 December 2026 (UTC). Its 64 successful
jobs cover all $65\,536$ paths and contain $852\,928$ circuits and
$1\,835\,008$ shots, including preparation controls. The physical line, ordered as
$(a_L,s_1,\ldots,s_{10},a_R)$, is
$(106,116,115,114,113,112,111,101,91,81,80,90)$. Compilation
used Qiskit 2.5.2, optimization level 3, and transpiler seed 11.

\bibliography{open_quantum}
\end{document}